\documentclass[10pt,twocolumn,letterpaper]{article}

\usepackage[pagenumbers]{wacv} 

\usepackage{array}
\usepackage{multirow}
\usepackage{graphicx}
\usepackage{tikz}
\usepackage{pifont}
\usepackage{xfrac}
\usepackage[table]{xcolor}
\usepackage{tabularx}

\newcommand{\du}[1]{\makebox[0.7em][l]{#1}} 

\renewcommand{\arraystretch}{1.125}
\newcolumntype{Y}{>{\centering\arraybackslash}X} 
\usepackage{xr-hyper}
\usepackage{xcite}
\usepackage{nicematrix}
\usepackage{placeins}
\usepackage{float}

\definecolor{wacvblue}{rgb}{0.21,0.49,0.74}
\usepackage[pagebackref,breaklinks,colorlinks,allcolors=wacvblue]{hyperref}

\def\wacvPaperID{1034} 
\def\confName{WACV}
\def\confYear{2027}

\title{BiggerGeoSound: Scaling and Rethinking
Bioacoustic\\ Cross-View Geo-Localization}

\author{
Robin-Nico Kampa$^{1}$ \quad Fabian Deuser$^{1}$ \quad Konrad Habel$^{1}$ \\
Anna Bößendörfer$^{1}$ \quad Tobias Hallmen$^{2}$ \quad Norbert Oswald$^{1}$ \\[0.5em]
\parbox{0.95\textwidth}{\centering\small
$^{1}$Institute of Distributed Intelligent Systems (ETTI~2), University of the Bundeswehr Munich, Neubiberg, Germany \\
$^{2}$Chair for Human-Centered Artificial Intelligence, University of Augsburg, Augsburg, Germany \\[0.3em]
{\tt \{robin-nico.kampa, fabian.deuser, anna.boessendoerfer, norbert.oswald\}@unibw.de, tobias.hallmen@uni-a.de}
}
}

\usepackage{etoolbox}
\newbool{gen_main}
\newbool{gen_apdx}

\usepackage{xr-hyper} 
\definecolor{wacvblue}{rgb}{0.21,0.49,0.74}
\usepackage[pagebackref,breaklinks,colorlinks,allcolors=wacvblue]{hyperref}

\setbool{gen_main}{true}
\setbool{gen_apdx}{true}

\newwrite\buildmodefile

\newcommand{\writebuildmodefile}{%
  \immediate\openout\buildmodefile=buildmode.tag
  \ifboolexpr{ bool {gen_main} and bool {gen_apdx} }{%
    \immediate\write\buildmodefile{full}%
  }{%
    \ifbool{gen_main}{%
      \immediate\write\buildmodefile{main}%
    }{}%
    \ifbool{gen_apdx}{%
      \immediate\write\buildmodefile{apdx}%
    }{}%
  }%
  \immediate\closeout\buildmodefile
}

\ifboolexpr{ not ( bool {gen_main} and bool {gen_apdx} ) }{%
  \IfFileExists{s4g_full.aux}{%
    \externaldocument[main-]{s4g_full}%
    \externaldocument[apdx-]{s4g_full}%
  }{}%
}{}%

\makeatletter
\newcommand{\disableexternalcitationlinks}{%
  \def\hyper@natlinkstart##1{\begingroup\color{wacvblue}}%
  \def\hyper@natlinkend{\endgroup}%
  \def\hyper@natanchorstart##1{}%
  \def\hyper@natanchorend{}%
}
\makeatother

\ifboolexpr{ not bool {gen_main} and bool {gen_apdx} }{%
  \AtBeginDocument{\disableexternalcitationlinks}%
}{}%

\DeclareRobustCommand{\nolinkref}[1]{%
  \textcolor{wacvblue}{\ref*{#1}}%
}

\DeclareRobustCommand{\nolinkeqref}[1]{%
  \textcolor{wacvblue}{(\ref*{#1})}%
}

\DeclareRobustCommand{\mref}[1]{%
  \ifbool{gen_main}
    {\ref{#1}}
    {\nolinkref{main-#1}}%
}

\DeclareRobustCommand{\aref}[1]{%
  \ifbool{gen_apdx}
    {\ref{#1}}
    {\nolinkref{apdx-#1}}%
}

\DeclareRobustCommand{\meqref}[1]{%
  \ifbool{gen_main}
    {\eqref{#1}}
    {\nolinkeqref{main-#1}}%
}

\DeclareRobustCommand{\aeqref}[1]{%
  \ifbool{gen_apdx}
    {\eqref{#1}}
    {\nolinkeqref{apdx-#1}}%
}

\ifboolexpr{ not bool {gen_main} and bool {gen_apdx} }{%
  \IfFileExists{s4g_full.aux}{%
    \externalcitedocument{s4g_full}%
  }{%
    \PackageWarning{Spectrum4Geo}{%
      s4g_full.aux missing. Compile with gen_main=true and gen_apdx=true first%
    }%
  }%
}{}%

\begin{document}

\writebuildmodefile

\ifbool{gen_main}{%
  \maketitle
  \begin{abstract}
Sound carries rich geographic information - acoustic patterns correlate with environments, making audio a natural cue for geo-localization. While this task may never be solved at high precision, deep learning approaches enable soundscape mapping for urban planning, noise monitoring, and biodiversity assessment.
To advance sound-driven cross-view geo-localization and soundscape mapping, especially for biodiversity assessment, we introduce the BiggerGeoSound dataset, new continent-aware metrics, and our Spectrum4Geo approach.
BiggerGeoSound comprises over 1.47 million recordings totaling more than 14,000 hours of audio, with an emphasis on animal vocalizations drawn from over 1.28 million observations. Our continent-aware metrics reveal continent-level bias in the model's retrieval behavior. This matters for sound-driven geo-localization, where such bias can be amplified by the task's high uncertainty.
Spectrum4Geo avoids textual metadata and modality-specific branches by using a shared-weight Vision Transformer trained with contrastive learning to align mel-spectrograms and overhead imagery. 
Its spectrogram chunking strategy supports variable-length audio in training and evaluation, with the largest retrieval gains on long recordings.
Spectrum4Geo achieves state-of-the-art retrieval on GeoSound without metadata and even surpasses metadata-based approaches on SoundingEarth.
Altogether, our contributions form a continent-aware framework for sound-driven cross-view geo-localization and large-scale soundscape mapping. We demonstrate its soundscape mapping potential, including a showcase distinguishing acoustically similar sister species, while the metrics provide new insights into geographic bias.
Our code, model weights and dataset metadata are publicly available at \url{https://github.com/Strolchii/Spectrum4Geo}.
\end{abstract}

  \section{Introduction}
Acoustic cues play an important role in how humans perceive and interpret environments. Many everyday sounds are strongly linked to specific geographic settings: waves, seabirds, and ship engines are typical of coastal areas, while animal vocalizations, church bells, and agricultural machinery are more commonly associated with rural environments. If these cues do not align with the expected scene, the perceived environment may appear incongruent. This close relationship between acoustic patterns and geographic context suggests that sounds can provide useful information about a recording's location~\cite{aburawis2018integrated}. These correlations motivate the field of sound-driven cross-view geo-localization. 


Unlike vision-driven cross-view geo-localization approaches~\cite{shi2019spatial,zhu2022transgeo,deuser2023sample4geo}, sound-driven approaches rely on audio, a complementary modality with its own characteristics and biases. While sound does not directly preserve spatial layout, it contains acoustic cues about environments, activities, and sound sources. Sound-driven cross-view geo-localization aims to make these cues usable. 
A particularly relevant direction, and a central focus of this work, is soundscape mapping - the creation of geographically anchored acoustic maps for urban planning, noise monitoring, and biodiversity assessment~\cite{geoclap,psm,sat2sound}.

Beyond methodological challenges, progress in sound-driven geo-localization is influenced by the availability of large-scale datasets and by geographic imbalances in existing benchmarks. Many datasets are dominated by recordings from few regions, making conventional retrieval metrics less informative and potentially masking continent-level localization performance. At the same time, large collections of geotagged animal vocalizations offer an opportunity to study geographically grounded acoustic patterns. 

Finally, existing methods~\cite{geoclap, psm, sat2sound} use only part of the audio samples, as no current approach leverages the full duration of recordings during both training and evaluation.

\newpage

Motivated by the potential of acoustic cues for geographic retrieval and by the limitations of current datasets, evaluation protocols, and audio-processing pipelines, we make the following contributions:
\begin{itemize}
    \item We present \textbf{BiggerGeoSound}, a large-scale dataset of over 1.47 million geotagged audio recordings totaling more than 14 thousand hours, with over 1.28 million animal vocalizations from iNaturalist.
    \item We introduce \textbf{Spectrum4Geo}, a multimodal approach, illustrated in Figure~\ref{fig:spectrum4geo_approach}, which employs a mel-spectrogram \textbf{chunking strategy} to leverage long audio recordings during training and evaluation.
    \item We propose \textbf{continent-aware metrics} to quantify and address geographic prediction bias learned from continentally imbalanced training data. 
    \item We achieve \textbf{state-of-the-art} retrieval on SoundingEarth as well as on GeoSound in the audio-satellite-only setting (i.e.\ without metadata).
    \item We further demonstrate \textbf{advanced soundscape mapping capabilities}, down to comparative soundmaps of closely related species.
\end{itemize}

\begin{figure}[ht]
    \centering
    \includegraphics[width=0.925\linewidth, clip]{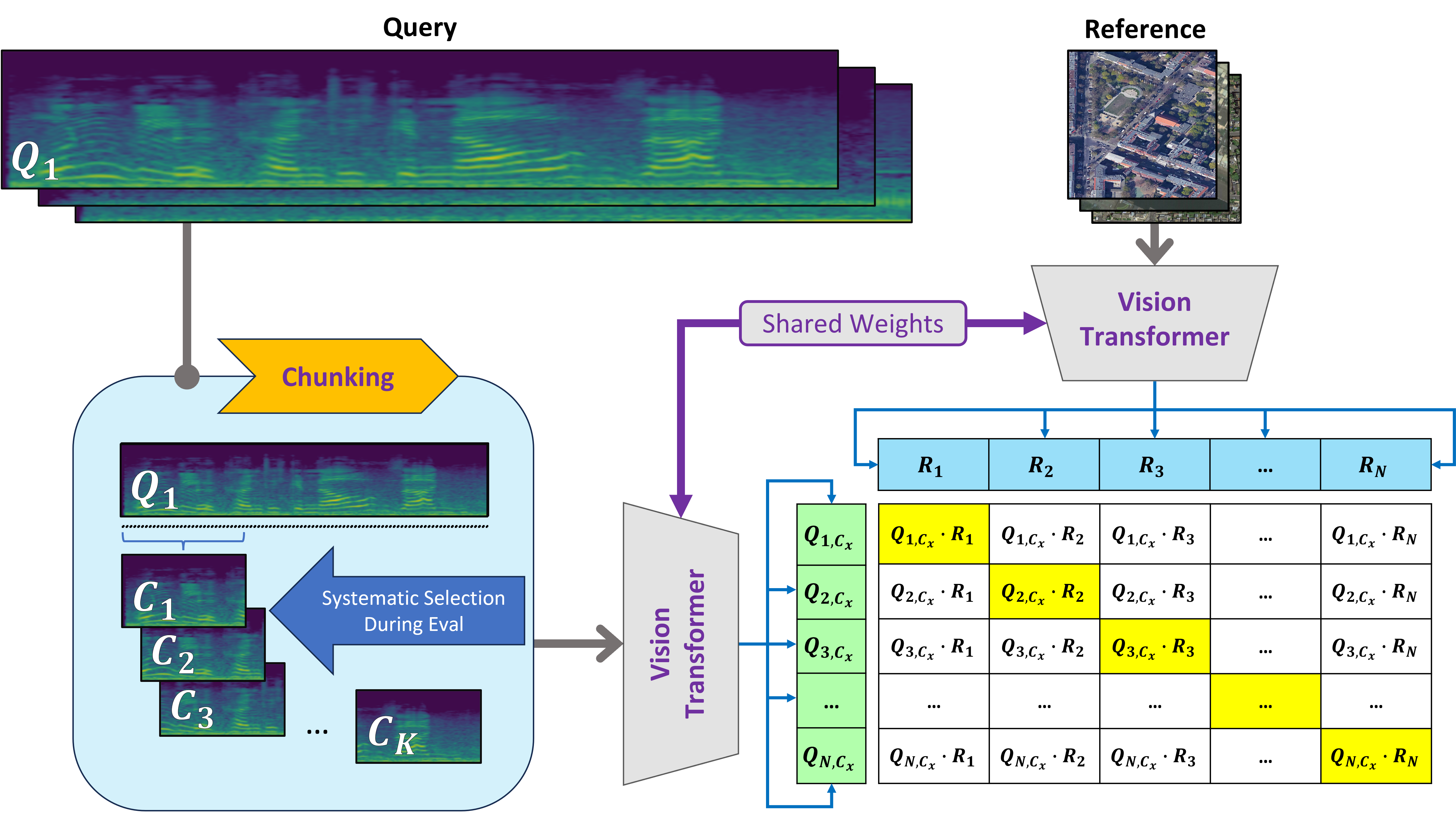}
    \caption{Architecture overview of \textbf{Spectrum4Geo}. We employ an off-the-shelf DINOv3 
    vision transformer as a shared-weight encoder for both modalities. Chunks are aligned with satellite imagery via cosine similarity within a symmetric InfoNCE loss.}
    \label{fig:spectrum4geo_approach}
\end{figure}
  \section{Related Work}
\label{sec:related_work}

\textbf{Cross-view Geo-Localization and Soundscape Mapping.}
Cross-view geo-localization determines the geographic location of a query by matching it against a database of geo-referenced satellite or aerial images. Visual approaches such as Sample4Geo~\cite{deuser2023sample4geo} achieve state-of-the-art performance, but remain susceptible to recording bias from camera equipment, orientation, seasonal changes, lighting, and occlusions~\cite{wang2023view, li2025robust}. In addition, outdated satellite imagery can further degrade performance due to spatial and visual mismatch~\cite{deuser2025temporal, deng2025spatiotemporal}.

Sound-driven cross-view geo-localization replaces the visual query with an audio recording. Heidler et al.~\cite{soundingearth} established the task with the SoundingEarth dataset, pairing geotagged audio from Aporee~\cite{aporee} with satellite imagery. 

GeoCLAP~\cite{geoclap} incorporated CLAP-based embeddings and textual metadata; PSM~\cite{psm} introduced the $\sim$309k-sample GeoSound dataset (iNaturalist~\cite{iNaturalist}, YFCC100M~\cite{thomee2016yfcc100m}, Aporee, Freesound~\cite{freesound}) and leverages the full audio length during training via random cropping but not at evaluation time; and Sat2Sound~\cite{sat2sound} added a generative component for satellite-to-sound synthesis. Despite progress, demanding metrics like Recall@1 remain low. Beyond retrieval, soundscape mapping spatially visualizes audio-satellite similarity scores, supporting urban planning, environmental monitoring, and biodiversity assessment~\cite{aburawis2018integrated}.

For a fair comparison, sound-driven cross-view approaches should be distinguished by their input modalities: tri-modal methods exploit metadata in addition to audio and satellite imagery~\cite{geoclap, psm, sat2sound}, whereas bi-modal methods rely solely on audio-satellite pairs~\cite{soundingearth}.

\noindent \textbf{Audio Redundancy and Chunking.}
Many audio encoders used in geo-localization, such as AST~\cite{gong2021ast}, PANNs~\cite{kong2020panns}, and BEATs~\cite{chen2022beats}, are typically applied to fixed-length audio segments. Although modern audio foundation models such as Wav2Vec2~\cite{baevski2020wav2vec} and Whisper~\cite{radford2023robust} can process considerably longer recordings through established chunking or windowing strategies, sound-driven geo-localization methods typically rely on fixed-length audio segments during training and evaluation. 

This limitation matters because longer recordings often mix location-relevant cues with silence, repetition, or other non-discriminative content. Thus, the key challenge is to identify and exploit the informative segments.
More generally, the presence of redundant or irrelevant information has been shown to negatively affect performance across different fields, including multi-view fusion~\cite{kampa2025viewsparsifier, bhatt2025gromo, ou2025incomplete}, multi-modal learning~\cite{wang2022countering}, and multi-encoder language models~\cite{wang2025investigating}. Prior sound-driven geo-localization approaches~\cite{geoclap, soundingearth, psm, sat2sound} either crop fixed segments or use random crops only during training, leaving the effective utilization of information distributed across longer recordings largely unexplored.
Chunking long inputs is a standard technique for audio models~\cite{baevski2020wav2vec, radford2023robust}. We apply it to sound-driven cross-view geo-localization and quantify its effect across datasets in Table~\ref{tab:chunking_onoff}.
  \section{The BiggerGeoSound Dataset}
\label{sec:dataset}
The original GeoSound dataset~\cite{psm} consists of $\sim$309k geotagged audio recordings from iNaturalist~\cite{iNaturalist} (114k), YFCC100M~\cite{thomee2016yfcc100m} (96k), Aporee~\cite{aporee} (49k), and Freesound~\cite{freesound} (49k). Notably, the Aporee portion corresponds to the SoundingEarth dataset, which is also considered individually in this work.

\begin{figure*}[ht]
    \centering
    \includegraphics[width=0.8565\linewidth, trim=0 0 0 0, clip]{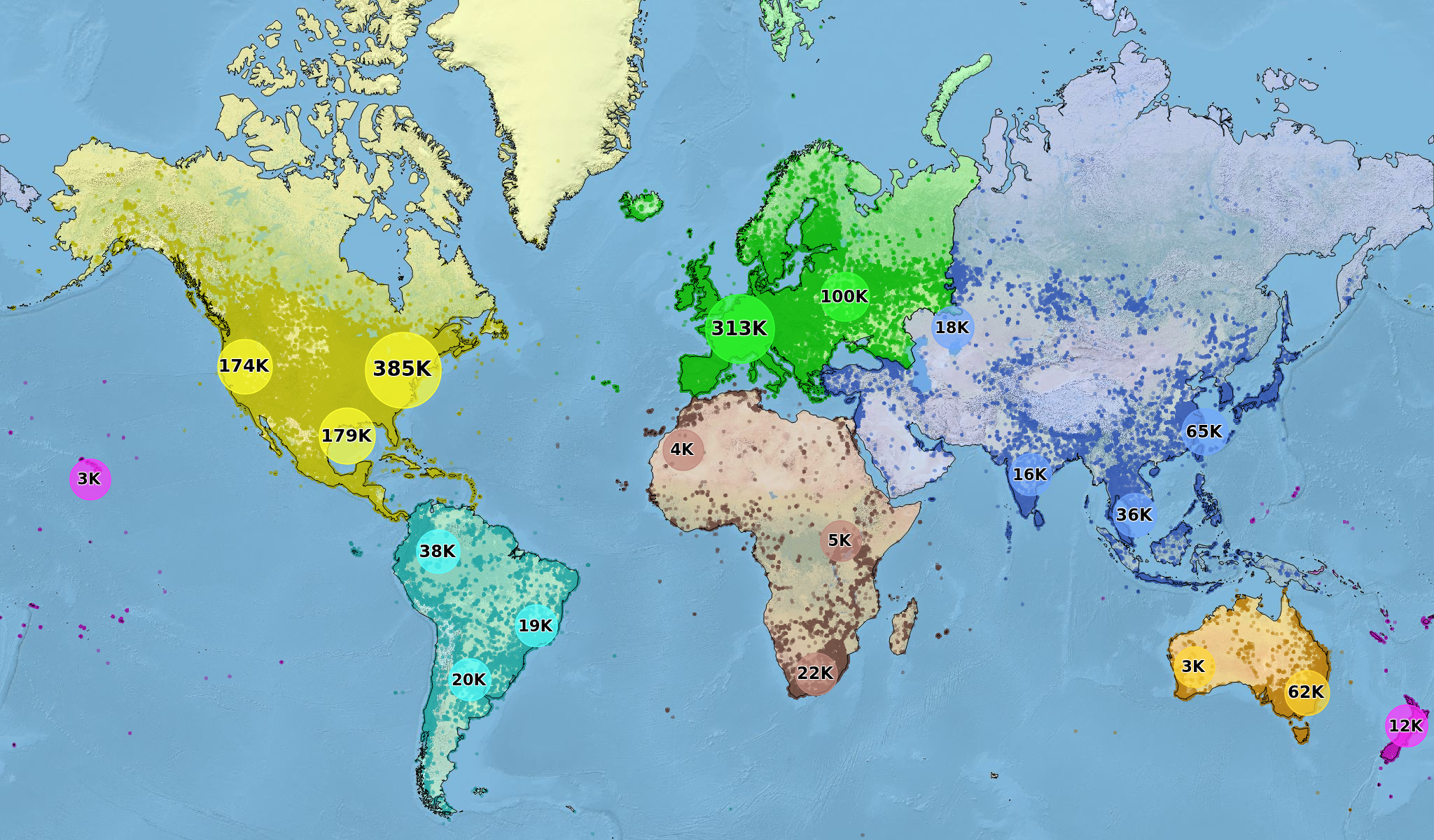}
    \caption{Geographical distribution of the BiggerGeoSound dataset with highlighted continental cluster centers.
    The underlying world map is based on~\cite{Esri2024}, with continent assignments following the classification scheme from~\cite{WorldContinents2023}.}
    \label{fig:bigger_geosound_map}
\end{figure*}

Inspired by~\cite{psm}, we created BiggerGeoSound, retaining all YFCC100M, Freesound, and Aporee samples but replacing the 114,603 iNaturalist entries with over 1.28M newly collected geotagged animal sounds from iNaturalist~\cite{iNaturalist}. 

We queried the iNaturalist Export API for all \textit{verifiable} observations containing sound recordings, across all quality grades and identification statuses. Verifiability guarantees a date, location, and media evidence of a wild organism, which is all our geotag-based task requires: we therefore include all quality grades rather than restricting to \textit{research grade}, which certifies taxonomic consensus rather than spatial validity and is not required here. 70.5\% nonetheless meet research-grade quality.
They span over five decades, from an Eastern Spadefoot toad recorded in Illinois, USA on April~4, 1973 to a Small Western Froglet recorded in roadside ditches in Australia on July~14, 2025. 
Corresponding metadata - including coordinates, taxonomic classifications (kingdom to subspecies), taxon category, and observer information - were compiled on the same date. This resulted in over 1.47 million geotagged samples (see Table~\ref{tab:biggergeosound_splits}), 4.8 times as many as GeoSound~\cite{psm}, with full iNaturalist observer and taxonomic metadata.

All audio samples were paired with corresponding satellite imagery from Bing Maps at 0.3~m, 0.6~m, and 9.55~m ground sampling distance (GSD). The substantial increase in animal-related sounds may help the model better differentiate between species-specific vocalizations and thereby improve finer-grained soundscape mapping.

The benchmark is thus deliberately bioacoustic: evaluation targets animal-vocalization retrieval rather than general environmental soundscapes, which remain covered by our SoundingEarth and GeoSound comparisons. Full release contents and licenses are detailed in Appendix~\aref{app:availability}.

\subsection{Audio Properties}

Table~\ref{tab:biggergeosound_splits} reveals a notable imbalance: while iNaturalist dominates in sample count (86.83\%), it contributes less than half of the total audio duration (48.96\%). In contrast, Aporee and Freesound together account for only 6.64\% of samples but 43.99\% of the total duration, reflecting their substantially longer recordings.

The distribution of audio durations is shown in Figure~\ref{fig:duration_distribution}, with summary statistics in Table~\ref{tab:duration_stats}.
iNaturalist recordings are typically short (median 13.91\,s), whereas Aporee and Freesound contain considerably longer samples with medians of 180\,s and 66\,s, respectively. YFCC100M falls in between with a median of 29.26\,s. The overall dataset spans durations from 0.01\,s up to 6.84\,h.
Table~\ref{tab:sampling_rates} shows that the majority of recordings use standard sampling rates of 44.1\,kHz or 48.0\,kHz.
Notably, 98.9\% of the 25,029 iNaturalist samples recorded at 200.0\,kHz and above are ultrasonic bat recordings (Chiroptera), namely 24,761 samples.

\newlength{\colL}\setlength{\colL}{1.105cm}
\newlength{\colW}\setlength{\colW}{1.15cm}
\newcommand{\mc}{--\hphantom{,000}}

\begin{table*}[ht]
\centering
\caption{Sample counts, audio duration (in hours), and split composition of the BiggerGeoSound dataset.}
\label{tab:biggergeosound_splits}
\footnotesize
\setlength{\tabcolsep}{6.395pt}
  \begin{NiceTabular}{l rr rr rr rr I rr}[custom-line = {letter = I, tikz = dashed}]
  \toprule
  \multirow{2}{*}{\textbf{Source}} & \multicolumn{2}{c}{\textbf{Total}} & \multicolumn{2}{c}{\textbf{Train}} & \multicolumn{2}{c}{\textbf{Val}} & \multicolumn{2}{c}{\textbf{Test}} & \multicolumn{2}{c}{\textbf{\textcolor{red!60!black}{Unassigned}}} \\
  \cmidrule(lr){2-3}\cmidrule(lr){4-5}\cmidrule(lr){6-7}\cmidrule(lr){8-9}\cmidrule(lr){10-11}
   & \hphantom{.}Samples\hphantom{.} & \hphantom{.}Hours\hphantom{.} & \hphantom{.}Samples\hphantom{.} & \hphantom{.}Hours\hphantom{.} & \hphantom{.}Samples\hphantom{.} & \hphantom{.}Hours\hphantom{.} & \hphantom{.}Samples\hphantom{.} & \hphantom{.}Hours\hphantom{0.} & \textcolor{red!60!black}{\hphantom{.0}Samples\hphantom{.}} & \textcolor{red!60!black}{\hphantom{.}Hours\hphantom{.}} \\
  \midrule
  iNaturalist & 1,281,406 & 6,960.00 & 1,198,998 & 6,520.09 & 5,000 & 28.09 & 10,000 & \hphantom{.}57.21\hphantom{0.} & \hphantom{.0}\textcolor{red!60!black}{67,408}\hphantom{.} & \textcolor{red!60!black}{354.62} \\
  YFCC100M\hphantom{0} & 96,452 & 1,003.56 & 92,218 & 960.00 & \mc & \mc & \mc & \hphantom{.}\mc\hphantom{0.} & \hphantom{.0}\textcolor{red!60!black}{4,234}\hphantom{.} & \textcolor{red!60!black}{43.56} \\
  Aporee      & 49,284 & 3,312.27 & 47,203 & 3,176.43 & \mc & \mc & \mc & \hphantom{.}\mc\hphantom{0.} & \hphantom{.0}\textcolor{red!60!black}{2,081}\hphantom{.} & \textcolor{red!60!black}{135.84} \\
  Freesound   & 48,680 & 2,941.30 & 46,822 & 2,870.04 & \mc & \mc & \mc & \hphantom{.}\mc\hphantom{0.} & \hphantom{.0}\textcolor{red!60!black}{1,858}\hphantom{.} & \textcolor{red!60!black}{71.26} \\
  \midrule
  \textbf{Total} & \textbf{1,475,822} & \textbf{14,217.12} & \textbf{1,385,241} & \textbf{13,526.56} & \textbf{5,000} & \textbf{28.09} & \textbf{10,000} & \hphantom{.}\textbf{57.21}\hphantom{0.} & \hphantom{.0}\textbf{\textcolor{red!60!black}{75,581}}\hphantom{.} & \textbf{\textcolor{red!60!black}{605.27}} \\
  \bottomrule
  \end{NiceTabular}
  \end{table*}

\begin{figure*}[ht]
\centering
\begin{minipage}[t]{0.44\textwidth}
    \centering
    \vspace{5pt}
    \includegraphics[width=\linewidth]{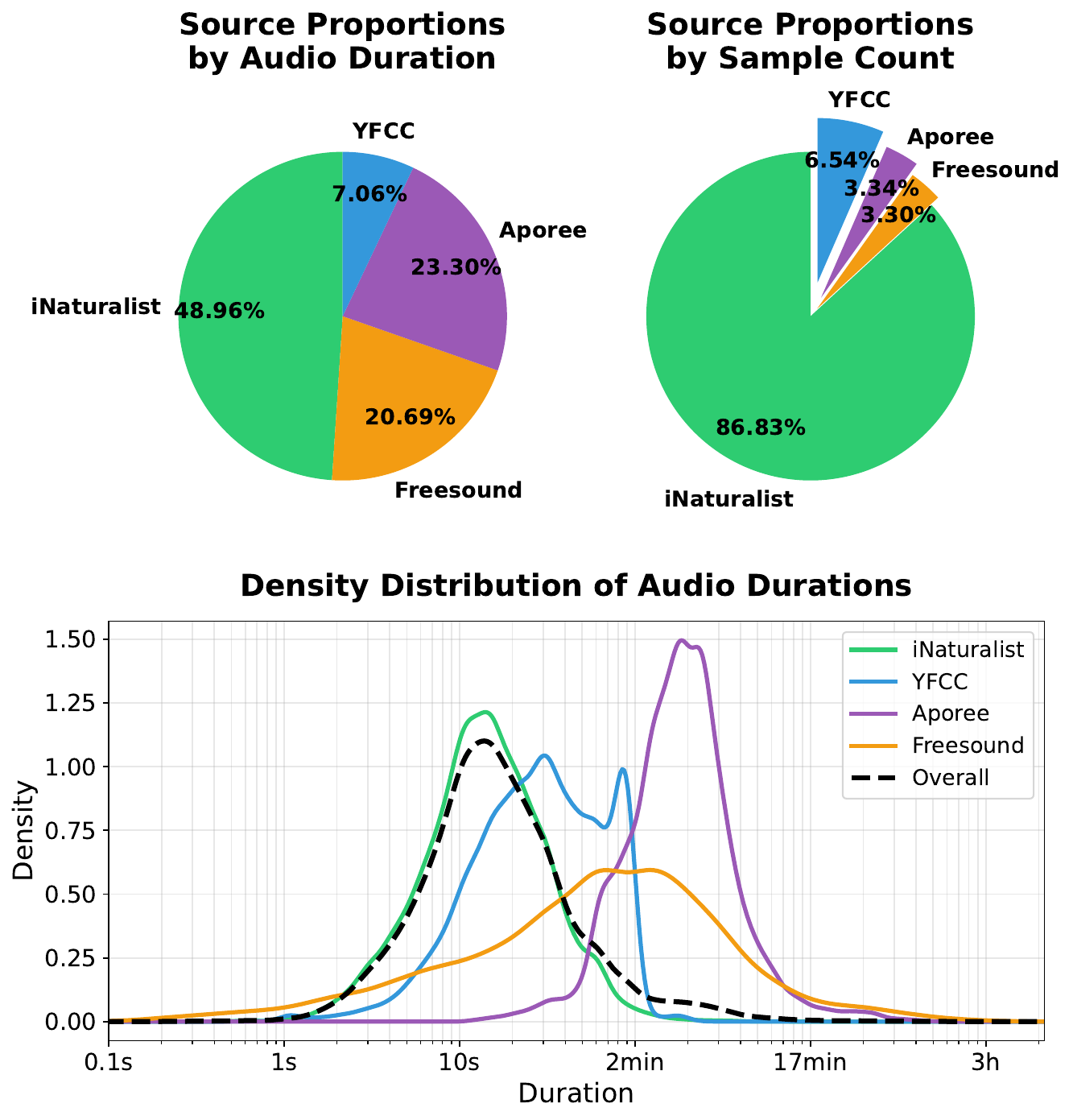}
    \captionof{figure}{BiggerGeoSound: Source proportions by audio duration and sample count (top), and audio duration distribution per source (bottom).}
    \label{fig:duration_distribution}
\end{minipage}%
\hfill
\begin{minipage}[t]{0.475\textwidth}
    \begin{center}
        \vspace{1.35ex}
        \footnotesize
        \captionof{table}{BiggerGeoSound: Audio duration statistics.}
        \label{tab:duration_stats}
        \begin{tabular}{w{l}{\colL} w{r}{\colW} w{r}{\colW} @{\hspace{11pt}} w{r}{\colW} w{r}{\colW} w{r}{\colW}}
        \toprule
        & \textbf{YFCC} & \textbf{Aporee} & \textbf{freesound} & \textbf{iNat} & \textbf{Overall} \\
        \midrule
        Min    & 0.05\,\du{s} & 11.74\,\du{s} & 0.01\,\du{s} & 0.01\,\du{s} & 0.01\,\du{s} \\
        Max    & 7.79\,\du{m} & 1.82\,\du{h} & 6.84\,\du{h} & 37.64\,\du{m} & 6.84\,\du{h} \\
        Mean   & 37.46\,\du{s} & 4.03\,\du{m} & 3.63\,\du{m} & 19.55\,\du{s} & 34.68\,\du{s} \\
        Median & 29.26\,\du{s} & 3.00\,\du{m} & 1.10\,\du{m} & 13.91\,\du{s} & 15.11\,\du{s} \\
        Std    & 28.11\,\du{s} & 4.75\,\du{m} & 10.71\,\du{m} & 24.93\,\du{s} & 2.34\,\du{m} \\
        \bottomrule
        \end{tabular}
        \vspace{5.55ex}
        \captionof{table}{BiggerGeoSound: Samples per sampling rate.}
        \label{tab:sampling_rates}
        \begin{tabular}{w{l}{\colL} w{r}{\colW} w{r}{\colW} @{\hspace{11pt}} w{r}{\colW} w{r}{\colW} w{r}{\colW}}
        \toprule
        \textbf{SR\,(kHz)} & \textbf{YFCC} & \textbf{Aporee} & \textbf{freesound} & \textbf{iNat} & \textbf{Overall} \\
        \midrule
          8.0   & \mc & \mc & 76 & 15,380 & 15,456 \\
          16.0  & \mc & \mc & 159 & 9,269 & 9,428 \\
          22.1  & \mc & \mc & 171 & 8,421 & 8,592 \\
          24.0  & \mc & \mc & 42,766 & 10,970 & 53,736 \\
          32.0  & \mc & \mc & 89 & 22,812 & 22,901 \\
          44.1  & 96,452 & 26,690 & 3,277 & 877,212 & 1,003,631 \\
          48.0  & \mc & 22,594 & 2,142 & 301,817 & 326,553 \\
          $>$48.0\hspace{0.3ex}--192.0 & \mc & \mc & \mc & 10,496 & 10,496 \\
          $\geq$200.0    & \mc & \mc & \mc & 25,029 & 25,029 \\
          \midrule
          \textbf{Total} & \textbf{96,452} & \textbf{49,284} & \textbf{48,680} & \textbf{1,281,406} & \textbf{1,475,822} \\
        \bottomrule
        \end{tabular}
    \end{center}
\end{minipage}
\end{figure*}

\subsection{Continents, Taxonomy, and Data Splitting}
The geographical distribution of BiggerGeoSound is shown in Figure~\ref{fig:bigger_geosound_map}. 
Samples are concentrated in Europe and North America, reflecting the bias of the underlying data sources, well documented for iNaturalist as the dominant contributor~\cite{di2021observing}: the Northern Hemisphere accounts for 1,307,792 (88.6\%) samples while the Southern Hemisphere contains only 168,030 (11.4\%), a skew that exceeds the distribution of land area, of which roughly 68\% lies north of the equator. 

The continental assignment methodology, a detailed breakdown per continent and split (Table~\aref{tab:biggergeosound_continents}), and analyses of temporal, climatic, and seasonal biases (Figure~\aref{fig:temporal_climate_seasonal}) are provided in Appendix~\aref{app:continental_distribution} and~\aref{app:temporal_climate}.

\subsection{Stratified Observer-Level Sampling}
\label{sec:sampling}

The validation and test splits are constructed exclusively from iNaturalist samples (5{,}000 / 0.34\% and 10{,}000 / 0.67\%, respectively), as iNaturalist is the only source providing observer and taxonomic metadata. This also allows us to evaluate the ability to exploit animal vocalizations for geo-localization.
Each sample is assigned a combined label of its continent and one of the five most frequent \texttt{iconic\_taxon\_name} categories (e.g., ``Europe$\mid$Aves'', ``Asia$\mid$Plantae''), yielding 35~continent-taxon strata in total. Approximately equal numbers are drawn per stratum. Within each split, no two samples may have overlapping satellite image footprints, preventing evaluation metrics from being inflated by duplicate reference images.

Analysing the dataset suggested two potential leakage channels: spatial overlap between training and evaluation tiles and observer identity. Because the two effects are confounded, we do not isolate their individual contributions. We therefore use observer-disjoint evaluation splits and remove training recordings whose footprints overlap those of evaluation samples. Footprints are defined at Bing zoom level~18 (0.6\,m/px), yielding disjoint training and evaluation tiles at benchmark zoom levels 18 and 19. This prevents recordings from the same observer or overlapping satellite footprints from appearing across the training and evaluation sets. The resulting evaluation sets contain 5,000 validation and 10,000 test recordings, while 14,212 additional training candidates are removed by the tile criterion.

A direct consequence of this stratified sampling is a substantially higher species diversity in the evaluation splits than in training (see Figure~\aref{fig:species_diversity} in Appendix~\aref{app:species_diversity}). 
The full sampling procedure and a comparison against alternative splitting strategies are given in Appendix~\aref{app:sampling_details} and~\aref{app:split_comparison}.
  \section{Methodology}

Spectrum4Geo, illustrated in Figure~\ref{fig:spectrum4geo_approach}, addresses a practical challenge in audio-satellite retrieval: recordings range from under one second to several hours, yet existing methods typically operate on fixed-length excerpts and do not aggregate evidence over the full recording at evaluation. We address this challenge with a spectrogram-level chunking scheme (Section~\ref{sec:chunking}) that samples one temporally jittered chunk during training and processes all chunks during evaluation using a shared-weight DINOv3 ViT, aligning their representations with a symmetric InfoNCE loss.

\begin{figure}[ht]
    \centering
    \includegraphics[width=0.955\linewidth]{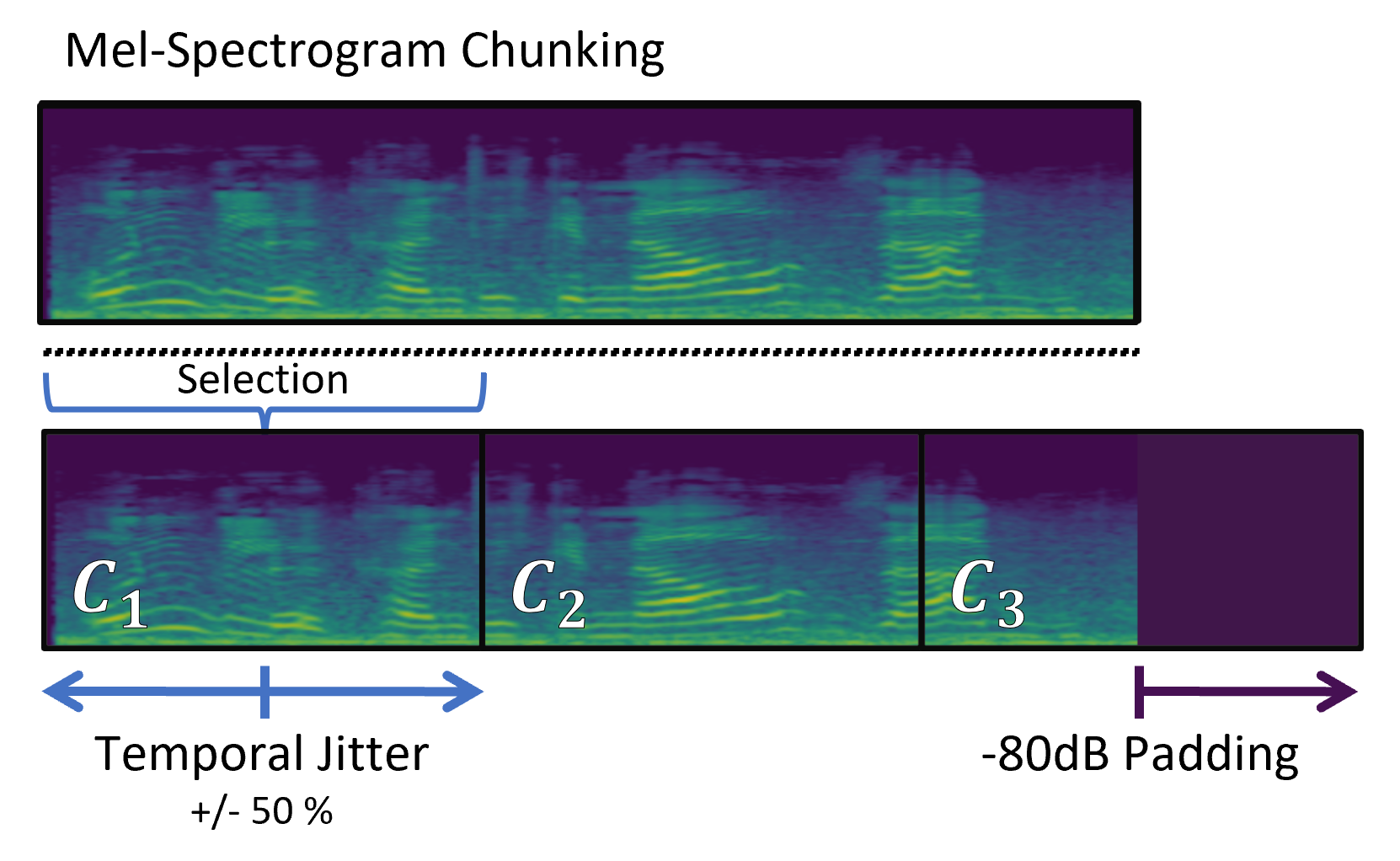}
    \caption{
    \textbf{Chunking at the mel-spectrogram level.}
    During training, a single chunk is drawn at random and shifted by a temporal jitter of up to $\pm50\%$ of the chunk width.
    During evaluation, all chunks $C_1, \ldots, C_{K}$ are systematically extracted and individually processed to leverage the full audio duration for similarity computation. The final chunk is padded with $-80\,\mathrm{dB}$ silence.}
    \label{fig:chunking}
\end{figure}

\subsection{Continent-Aware Metrics}
To ensure comparability with prior work~\cite{sat2sound, psm}, we report Recall@10\% and Median Rank. However, given the performance of our approach, Recall@10\% holds limited interpretive value and is complemented by Recall@1 and other low-rank Recall@$k$ metrics for a more meaningful assessment.
Following \cite{chasmai2025audio}, we also report the accuracy within a distance threshold, denoted as Recall@$\mathbf{k}$\,km, along with the Median Error Distance, particularly given that many samples were recorded in close spatial proximity. In addition, we introduce \textbf{continental-based metrics} to quantify potential geographic biases.
This is particularly relevant given the geographic recording bias toward Europe and North America in datasets such as SoundingEarth~\cite{soundingearth}, GeoSound~\cite{geoclap}, and BiggerGeoSound.

The proposed metrics measure the fraction of samples assigned to their correct continent and then average these values across continents. This makes geographic prediction biases explicit while giving each continent equal weight in the aggregate.

We follow the continent model of~\cite{WorldContinents2023}. The assignment procedure is detailed in Appendix~\aref{app:continental_distribution}.

To evaluate how accurately a model assigns samples to their correct continent, we define the \textbf{RegionWiseRecall} (Eq.~\ref{eq:recal_rw}), computed per continent. To obtain a continent-balanced global evaluation, we define the \textbf{ContinentalBalancedRecall} (Eq.~\ref{eq:recal_cb}), which averages RegionWiseRecall across all continents, ensuring fair consideration of underrepresented regions:

\begin{equation}
    \text{Recall}_{rw}(c) = \frac{\text{TP}_{c}}{\text{TP}_{c} + \text{FN}_{c}}
    \label{eq:recal_rw}
\end{equation}

\begin{equation}
    \text{Recall}_{cb} = \frac{1}{|R|} \sum_{r \in R} \text{Recall}_{rw}(r)
    \label{eq:recal_cb}
\end{equation}

\noindent where $c$ denotes a continent with true positives $\mathrm{TP}_c$ and false negatives $\mathrm{FN}_c$, and $R$ is the set of defined continents.

Per-continent retrieval metrics, in contrast, use a gallery restricted to the respective continent and therefore do not average to the global values.

\subsection{Chunking to Utilize the Full Audio Length}
\label{sec:chunking}
Each mel-spectrogram is partitioned into non-overlapping chunks of a fixed time length.
During training, a single chunk per sample is drawn at random with an additional temporal jitter of up to half the chunk width in either direction - i.e., the extraction window can shift up to the midpoint between two adjacent chunk positions. 
In addition to the jitter, satellite images are augmented with image compression, color jitter, blur or sharpening, and grid or coarse dropout. Each spectrogram chunk is rendered with the viridis colormap and augmented with color jitter, blur or sharpening, and grid or coarse dropout, as well as \textit{TimeMasking} and \textit{FrequencyMasking}~\cite{specaug} before being resized to the network's input size.
During evaluation, the entire query spectrogram is chunked up and all segments are processed by the model to leverage the full audio duration. The chunking procedure is illustrated in Figure~\ref{fig:chunking}.

The effectiveness of chunking is evaluated through an ablation study across all datasets in Table~\ref{tab:chunking_onoff}. An analysis of its impact on retrieval performance and distance-based metrics is provided in Section~\ref{sec:evaluation}.


\begin{table*}[t]
\centering
\footnotesize
\caption{Chunking on vs.\ off (better value per model in bold). A chunk spans $4608$\,px $\approx 49$\,s. \emph{1-chk\%}: share of recordings that fit in one chunk; \emph{\#chk}: mean chunks per recording. Chunking has a larger impact on eval splits with a higher mean number of chunks per recording.}
\label{tab:chunking_onoff}
\setlength{\aboverulesep}{0pt}%
\setlength{\belowrulesep}{0pt}%
\begin{tabular}{lcc|lc c cccccccccc}
\toprule
Dataset & 1-chk\%\hphantom{..} & \#chk\hphantom{..} & \hphantom{..}Sat & GSD $^{m}\!/_{px}$ & \hphantom{.}chk\hphantom{.} & \hphantom{.}R@1\hphantom{.} & \hphantom{.}R@5\hphantom{.} & R@10\% & R@1km & R@5km & MedErr & MeanErr & MR\hphantom{..} & R$_{cb}$@1 & R$_{cb}$@5 \\
\midrule
\multirow{2}{*}{SoundingEarth} & \multirow{2}{*}{\hphantom{..}1.6} & \multirow{2}{*}{\hphantom{..}6.25\hphantom{..}} & \multirow{2}{*}{\hphantom{..}Google} & \multirow{2}{*}{0.20} & \checkmark & \textbf{\hphantom{..}1.62} & \textbf{\hphantom{..}6.34} & \textbf{76.30} & \textbf{10.85} & \textbf{23.65} & \textbf{107.8} & \textbf{1707.4} & \textbf{152} & \textbf{48.46} & \textbf{61.92} \\
 & & & & & \ding{55} & \hphantom{..}1.14 & \hphantom{..}5.00 & 72.89 & \hphantom{..}9.20 & 20.99 & 155.3 & 2482.1 & 194 & 47.66 & 60.44 \\
\midrule
\multirow{4}{*}{GeoSound} & \multirow{4}{*}{63.1} & \multirow{4}{*}{\hphantom{..}3.07\hphantom{..}} & \multirow{2}{*}{\hphantom{..}Bing} & \multirow{2}{*}{0.60} & \checkmark & \textbf{\hphantom{..}0.58} & \textbf{\hphantom{..}2.45} & \textbf{63.05} & \textbf{\hphantom{..}2.41} & \textbf{\hphantom{..}5.51} & \textbf{1338.5} & \textbf{4041.7} & \textbf{514} & \textbf{40.69} & \textbf{59.68} \\
 & & & & & \ding{55} & \hphantom{..}0.53 & \hphantom{..}2.35 & 61.82 & \hphantom{..}2.33 & \hphantom{..}5.31 & 1373.5 & 4545.5 & 543 & 40.49 & 59.45 \\
\cmidrule(r){4-16}
 & & & \multirow{2}{*}{\hphantom{..}Sentinel} & \multirow{2}{*}{10\hphantom{0.}} & \checkmark & \textbf{\hphantom{..}0.50} & \textbf{\hphantom{..}2.13} & \textbf{66.11} & \textbf{\hphantom{..}1.82} & \textbf{\hphantom{..}4.75} & \textbf{1425.2} & \textbf{3976.1} & \textbf{468} & 44.00 & \textbf{56.59} \\
 & & & & & \ding{55} & \hphantom{..}0.43 & \hphantom{..}1.93 & 65.66 & \hphantom{..}1.71 & \hphantom{..}4.52 & 1468.3 & 4061.6 & 487 & \textbf{43.25} & 56.17 \\
\midrule
\multirow{6}{*}{BiggerGeoSound} & \multirow{6}{*}{94.0} & \multirow{6}{*}{1.08\hphantom{..}} & \multirow{2}{*}{\hphantom{..}Bing} & \multirow{2}{*}{0.30} & \checkmark & \hphantom{..}1.59 & \hphantom{..}5.23 & \textbf{71.84} & \hphantom{..}1.67 & \hphantom{..}2.02 & \textbf{1887.1} & \textbf{4754.2} & \textbf{296} & 55.77 & \textbf{75.30} \\
 & & & & & \ding{55} & \textbf{\hphantom{..}1.60} & \textbf{\hphantom{..}5.29} & 71.82 & \textbf{\hphantom{..}1.68} & \textbf{\hphantom{..}2.03} & 1893.7 & 4755.5 & 297 & \textbf{55.75} & 75.24 \\
\cmidrule(r){4-16}
 & & & \multirow{2}{*}{\hphantom{..}Bing} & \multirow{2}{*}{0.60} & \checkmark & \textbf{\hphantom{..}1.53} & \hphantom{..}5.59 & \textbf{73.43} & \textbf{\hphantom{..}1.57} & \textbf{\hphantom{..}1.96} & \textbf{1801.1} & \textbf{4659.4} & \textbf{278} & \textbf{57.03} & \textbf{76.77} \\
 & & & & & \ding{55} & \hphantom{..}1.52 & \textbf{\hphantom{..}5.63} & 73.41 & \hphantom{..}1.56 & \hphantom{..}1.95 & 1814.2 & 4666.4 & \textbf{278} & 56.85 & 76.73 \\
\cmidrule(r){4-16}
 & & & \multirow{2}{*}{\hphantom{..}Bing} & \multirow{2}{*}{9.55} & \checkmark & \hphantom{..}1.27 & \textbf{\hphantom{..}4.62} & \textbf{71.51} & \hphantom{..}1.32 & \hphantom{..}1.82 & \textbf{1690.1} & \textbf{4596.5} & \textbf{320} & \textbf{57.43} & \textbf{75.58} \\
 & & & & & \ding{55} & \textbf{\hphantom{..}1.29} & \hphantom{..}4.60 & 71.45 & \textbf{\hphantom{..}1.34} & \textbf{\hphantom{..}1.84} & \textbf{1690.1} & 4601.3 & 324 & 57.28 & 75.48 \\
\bottomrule
\end{tabular}
\end{table*}

\subsection{Soundscape Mapping Pipeline}
To build a large-scale soundscape map for a region, we fix a taxonomic target and retrieve its top-$k$ audio references from the European subset of BiggerGeoSound, ranked by LaBSE~\cite{feng2022language} similarity between the taxonomic query and each recording's textual metadata. A prototype embedding is then aggregated and compared via dot product with Bing zoom level~14 satellite tile embeddings of the target area. The coarse zoom keeps tile counts tractable over large regions, which also suffices given the regional scale of soundscapes.
 More details of the prototype construction, LaBSE-based retrieval, weighted aggregation and discriminativity filter are given in Appendix~\aref{app:soundscape-mapping}.
  \section{Evaluation}
\label{sec:evaluation}
The results in Table~\ref{tab:biggergeosound_gsd} present the main results of our Spectrum4Geo approach on the BiggerGeoSound dataset: overall, the finer resolutions consistently perform best, with 0.30\,m/px leading on R@1, R@1km, and R@5km and 0.60\,m/px on the remaining retrieval metrics, while 9.55\,m/px is ahead only on the coarse distance metrics (R@25km, R@200km, MedErr, MeanErr). 
Its lead on these coarse metrics should be read as an upper bound, since 91.76\% of its test recordings still share a satellite tile with a training recording (Appendix~\aref{app:split_comparison}).

For BiggerGeoSound we use observer-level splits, stratified by continent and taxon as described in Section~\ref{sec:sampling}, which strictly separate training and evaluation data by observer and
by satellite tile at zoom levels 18 and 19, rather than following the data splitting protocol of prior work~\cite{psm, sat2sound}.
For SoundingEarth and GeoSound we adopt the original evaluation splits of~\cite{psm}, thereby ensuring a directly comparable and fair evaluation against all prior approaches.

As we show in Tables~\ref{tab:biggergeosound_continent} and~\ref{tab:biggergeosound_regionwise}, the regional breakdown makes the recording-location bias of the dataset clearly visible: North America and Europe achieve the strongest performance, reflecting their higher representation in the training data, whereas less represented continents lag behind. $\text{Recall}_{rw}$ captures this behavior more explicitly by exposing continental-level confusions, while $\text{Recall}_{cb}$ condenses the same regional perspective into a single metric that balances performance across continents.

Table~\ref{tab:chunking_onoff} evaluates the proposed chunking strategy across all datasets. The gain scales with the mean number of chunks per recording: it is most effective on the predominantly multi-chunk SoundingEarth test split, clear on GeoSound, and essentially absent on BiggerGeoSound, where 94\% of the test samples fit into one chunk and the remaining differences are inconsistent in sign, effectively noise. 

A comparison with prior work in Table~\ref{tab:consolidated_results} reveals that Spectrum4Geo outperforms even tri-modal methods on SoundingEarth, while surpassing competing methods on GeoSound in the bi-modal setting.
This finding is particularly noteworthy, as the metadata-based variants benefit from textual captions that describe the recorded environment and the underlying sound source (e.g., a specific animal or acoustic scene) in considerable detail, which makes matching a sound to its corresponding satellite image substantially easier. 

\begin{table}[t]
\centering
\footnotesize
\caption{Cross-modal retrieval performance across datasets. Our method operates \emph{without} metadata. For each baseline \cite{geoclap,psm,sat2sound} we report the stronger retrieval direction (i2a = image-to-audio, a2i = audio-to-image); for our method both directions are identical. \textbf{Bold}: best within each metadata setting; \underline{underline}: best overall per dataset.}
\begin{tabular}{c|l|c|cc}
\hline
\multirow{2}{*}{\textbf{Dataset}} & \multirow{2}{*}{\textbf{Method}} & \multirow{2}{*}{\textbf{Metadata}} &
\multicolumn{2}{c}{\textbf{Retrieval}} \\
\cline{4-5}
 &  &  & \hphantom{0}R@10\%\hphantom{0} & \hphantom{0}MR\hphantom{0} \\
\hline
\multirow{6}{*}{GeoSound-Bing}
  & PSM-a2i \cite{psm} & \multirow{2}{*}{\checkmark}
      & 0.829 & \hphantom{0}248 \\
  & Sat2Sound-a2i \cite{sat2sound} &  & \textbf{\underline{0.875}} & \textbf{\hphantom{0}\underline{164}} \\
\cline{2-2}\cline{3-5}
  & GeoCLAP-a2i \cite{geoclap} & \multirow{4}{*}{\ding{55}}
      & 0.403 & 1464 \\
  & PSM-a2i \cite{psm} &  & 0.428 & 1344 \\
  & Ours &  & \textbf{0.631} & \textbf{\hphantom{0}514} \\
\hline
\multirow{5}{*}{GeoSound-Sentinel}
  & PSM-a2i \cite{psm} & \multirow{2}{*}{\checkmark}
      & 0.804 & \hphantom{0}283 \\
  & Sat2Sound-a2i \cite{sat2sound} &  & \textbf{\underline{0.872}} & \textbf{\hphantom{0}\underline{183}} \\
\cline{2-2}\cline{3-5}
  & GeoCLAP-a2i \cite{geoclap} & \multirow{3}{*}{\ding{55}}
      & 0.465 & 1141 \\
  & PSM-a2i \cite{psm} &  & 0.485 & 1061 \\
  & Ours &  & \textbf{0.661} & \textbf{\hphantom{0}468} \\
\hline
\multirow{5}{*}{SoundingEarth}
  & PSM-a2i \cite{psm} & \multirow{2}{*}{\checkmark}
      & 0.569 & \hphantom{0}447 \\
  & Sat2Sound-i2a \cite{sat2sound} &  & \textbf{0.626} & \textbf{\hphantom{0}358} \\
\cline{2-2}\cline{3-5}
  & GeoCLAP-a2i \cite{geoclap} & \multirow{3}{*}{\ding{55}}
      & 0.454 & \hphantom{0}667 \\
  & PSM-a2i \cite{psm} &  & 0.518 & \hphantom{0}543 \\
  & Ours &  & \textbf{\underline{0.763}} & \textbf{\hphantom{0}\underline{152}} \\
\hline
\end{tabular}\vspace{-1em}
\label{tab:consolidated_results}
\end{table}

\begin{table}[ht!]
\centering
\footnotesize
\caption{Comparison of our method on the BiggerGeoSound dataset across different ground sampling distances (GSD). All runs use 40 epochs.  MedErr and MeanErr are given in km. Best value per column in \textbf{bold}.}
\label{tab:biggergeosound_gsd}
\begin{tabular}{c|cccccc}
\hline
GSD $\sfrac{\mathrm{m}}{\mathrm{px}}$ & R@1 & R@5 & R@10 & R@100 & R@10\% & MR \\
\hline
0.30 & \textbf{1.59} & 5.23 & 8.53 & 31.48 & 71.84 & 296 \\
0.60 & 1.53 & \textbf{5.59} & \textbf{9.17} & \textbf{32.72} & \textbf{73.43} & \textbf{278} \\
9.55 & 1.27 & 4.62 & 7.75 & 30.23 & 71.51 & 320 \\
\hline
\hline
GSD $\sfrac{\mathrm{m}}{\mathrm{px}}$ & R@1km & R@5km & R@25km & R@200km & MedErr & MeanErr \\
\hline
0.30 & \textbf{1.67} & \textbf{2.02} & 4.17 & 12.80 & 1887.08 & 4754.25 \\
0.60 & 1.57 & 1.96 & 4.11 & 12.76 & 1801.13 & 4659.37 \\
9.55 & 1.32 & 1.82 & \textbf{4.22} & \textbf{13.75} & \textbf{1690.11} & \textbf{4596.45} \\
\hline
\end{tabular}
\end{table}

However, this reflects a rather idealized scenario that our method deliberately does not target, as such annotated data is expensive to obtain. Instead we focus on the simpler and more practical task of plain audio-image retrieval, where our approach shows its strongest results. 

\begin{table}[ht!]
\centering
\footnotesize
\caption{Per-continent performance of our method on the BiggerGeoSound dataset, using the run from Table~\ref{tab:biggergeosound_gsd} at zoom level 19 (0.30~$\sfrac{\mathrm{m}}{\mathrm{px}}$ GSD, 40 epochs). Samples denotes the number of evaluation samples per region; MeanErr is given in km. Metrics use a continent-restricted gallery and do not aggregate to Table~\ref{tab:biggergeosound_gsd}.
\colorbox{blue!20}{North America} and \colorbox{red!15}{Oceania} are the
continents with the most and the fewest training samples, respectively.}
\label{tab:biggergeosound_continent}
\begin{tabularx}{\linewidth}{l|>{\centering\arraybackslash}p{0.95cm}|>{\centering\arraybackslash}p{0.6cm}*{5}{Y}}
\hline
Continent & Samples & R@1 & R@5 & R@10 & R@100 & MR & MeanErr \\
\hline
Africa        & \hphantom{0}821 & 2.92 & \hphantom{0}7.92 & 13.15 & 45.19 & 125 & 2031.55 \\
Asia          & 1560 & 1.86 & \hphantom{0}7.24 & 11.09 & 45.77 & 125 & 2466.31 \\
Australia     & 1475 & 1.36 & \hphantom{0}4.41 & \hphantom{0}8.68 & 39.93 & 163 & \hphantom{0}908.73 \\
Europe        & 2033 & 1.48 & \hphantom{0}5.56 & \hphantom{0}9.20 & 36.99 & 202 & 1027.92 \\
\rowcolor{blue!20}
North A.      & 2059 & 4.32 & 12.34 & 19.14 & 54.06 & \hphantom{0}80 & 1159.54 \\
\rowcolor{red!15}
Oceania       & \hphantom{0}568 & 2.99 & \hphantom{0}8.98 & 14.96 & 60.04 & \hphantom{0}69 & 1637.97 \\
South A.      & 1484 & 1.62 & \hphantom{0}6.40 & 10.31 & 39.62 & 170 & 2274.54 \\
\hline
\end{tabularx}
\end{table}

\begin{table}[ht!]
\centering
\footnotesize
\caption{Continental evaluation of our method on the BiggerGeoSound dataset, using the run from Table~\ref{tab:biggergeosound_gsd} at zoom level 19 (0.30~$\sfrac{\mathrm{m}}{\mathrm{px}}$ GSD, 40 epochs).
We report the per-continent RegionWiseRecall (Eq.~\ref{eq:recal_rw}) and the
continent-balanced average Recall$_{cb}$ (Eq.~\ref{eq:recal_cb}).
Samples denotes the number of valid evaluation samples per region.
\colorbox{blue!20}{North America} and \colorbox{red!15}{Oceania} are the
continents with the most and the fewest training samples, respectively.}
\label{tab:biggergeosound_regionwise}
\begin{tabularx}{\linewidth}{l|>{\centering\arraybackslash}p{0.95cm}|>{\centering\arraybackslash}p{1.1cm}*{3}{Y}}
\hline
Continent & Samples & $\text{R}_{rw}$@1 & $\text{R}_{rw}$@5 & $\text{R}_{rw}$@10 & $\text{R}_{rw}$@50 \\
\hline
Africa        & \hphantom{0}821 & 31.06 & 56.39 & 69.55 & 91.23 \\
Asia          & 1560 & 56.22 & 77.88 & 84.55 & 95.19 \\
Australia     & 1475 & 66.44 & 82.44 & 87.12 & 96.95 \\
Europe        & 2033 & 71.03 & 82.83 & 86.37 & 94.59 \\
\rowcolor{blue!20}
North A.      & 2059 & 81.30 & 90.68 & 93.35 & 97.77 \\
\rowcolor{red!15}
Oceania       & \hphantom{0}568 & 34.68 & 59.51 & 68.66 & 90.14 \\
South A.      & 1484 & 49.66 & 77.36 & 85.51 & 96.56 \\
\hline
\hline
\rowcolor{yellow!15}
Continent & Samples & $\text{R}_{cb}$@1 & $\text{R}_{cb}$@5 & $\text{R}_{cb}$@10 & $\text{R}_{cb}$@50 \\
\hline
\rowcolor{yellow!15}
Overall & 10000 & 55.77 & 75.30 & 82.16 & 94.63 \\
\hline
\end{tabularx}
\end{table}

Finally, note that for our method the image-to-audio and audio-to-image scores are identical, as we perform classical retrieval in a shared embedding space using symmetric cosine similarity between audio and image embeddings, unlike tri-modal approaches such as GeoCLAP~\cite{geoclap}, PSM~\cite{psm}, or Sat2Sound~\cite{sat2sound}.

\subsection{Soundscape Mapping Results}

In Figure~\ref{fig:sciurus-carolinensis}, we showcase a soundscape map of the invasive species Eastern Gray Squirrel (\emph{Sciurus carolinensis}) generated by our Spectrum4Geo approach. In the United Kingdom, the core of its European invasive range, the high-similarity region aligns with the GBIF-derived range~\cite{gbif_sciurus_carolinensis}, consistent with observed occurrence patterns.

\begin{figure}[ht!]
    \centering
    \includegraphics[width=1.0\linewidth]{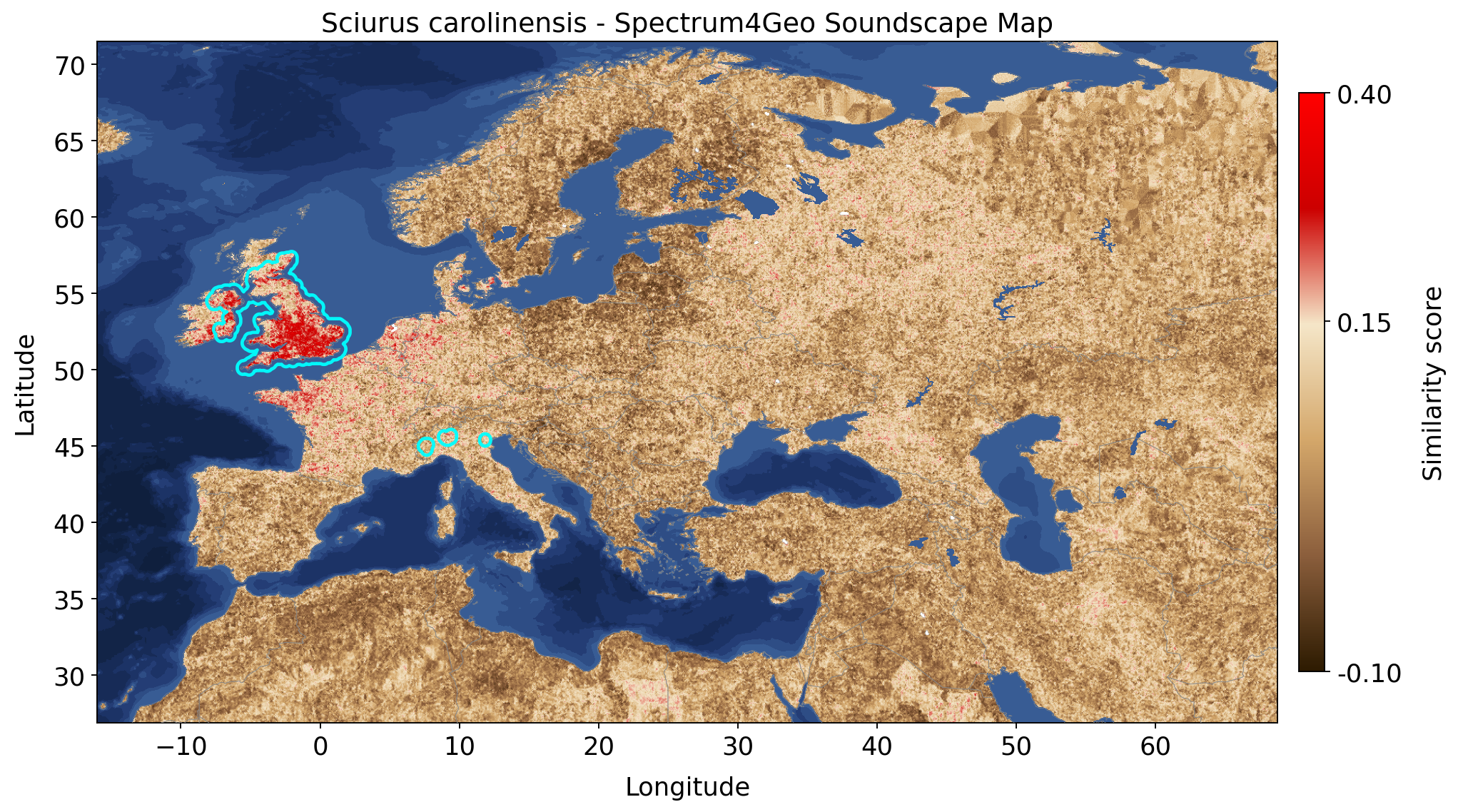}
    \caption{Soundscape similarity map for the invasive Eastern Gray Squirrel
    (\emph{Sciurus carolinensis}). The cyan outline marks its core invasive
    range in Europe, derived from GBIF occurrence records
    \cite{gbif_sciurus_carolinensis}. Marine bathymetry from \cite{naturalearth};
    country borders following the classification scheme
    from~\cite{WorldContinents2023}.}
    \label{fig:sciurus-carolinensis}
\end{figure}

Figure~\ref{fig:bombina} further demonstrates that Spectrum4Geo can distinguish between closely related sister species. Within both native ranges, the predicted dominance agrees with the reference distribution, while the contact zone in central Europe is recovered as a smooth gradient. Far from either native range, however, the current setup still assigns each tile to one of the two species because no explicit unknown or out-of-distribution score is used. As a result, tiles matching neither habitat are nevertheless colored.
\textbf{Both maps suggest} that Spectrum4Geo has internalized substantial implicit habitat knowledge through satellite-audio pretraining. 

\begin{figure*}[ht!]
    \centering
    \includegraphics[width=1.0\linewidth]{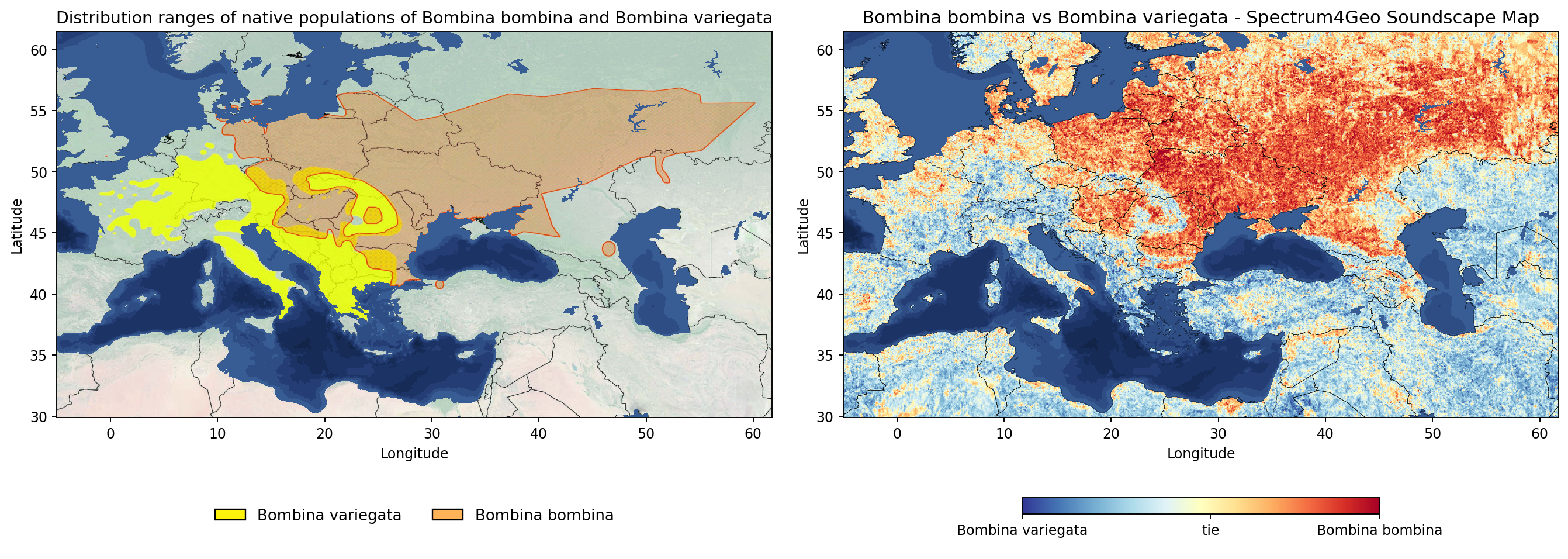}
    \caption{Left: Native distribution ranges of both species,
    adapted from \cite{vacher2020genetic}.
    Right: Sister-species Soundscape dominance map for European Fire-Bellied Toad (\emph{Bombina bombina})
    and Yellow-Bellied Toad (\emph{Bombina variegata}). 
    Marine bathymetry from \cite{naturalearth};
    country borders following the classification scheme
    from~\cite{WorldContinents2023}.}
    \label{fig:bombina}
\end{figure*}

Figure~\ref{fig:acoustic-complexity} aggregates the pipeline over five sound-production-mechanism prototypes. The brightest tiles in Europe consistently fall on mountain ridges, larger cities and major rivers, locations where multiple acoustic niches overlap (open upland habitats, anthropogenic urban sounds, riparian vegetation) and no single mechanism dominates. Tiles outside Europe appear on average brighter than the European mean, which is partly an artifact of our Europe-only reference set, but the same coastline-and-mountain pattern is preserved there too.
Together, these three maps suggest that Spectrum4Geo has encoded a substantial amount of additional information about habitats, species and acoustic environments within the network, well beyond what its direct training objective would imply.

\begin{figure}[ht!]
    \centering
    \includegraphics[width=1.0\linewidth]{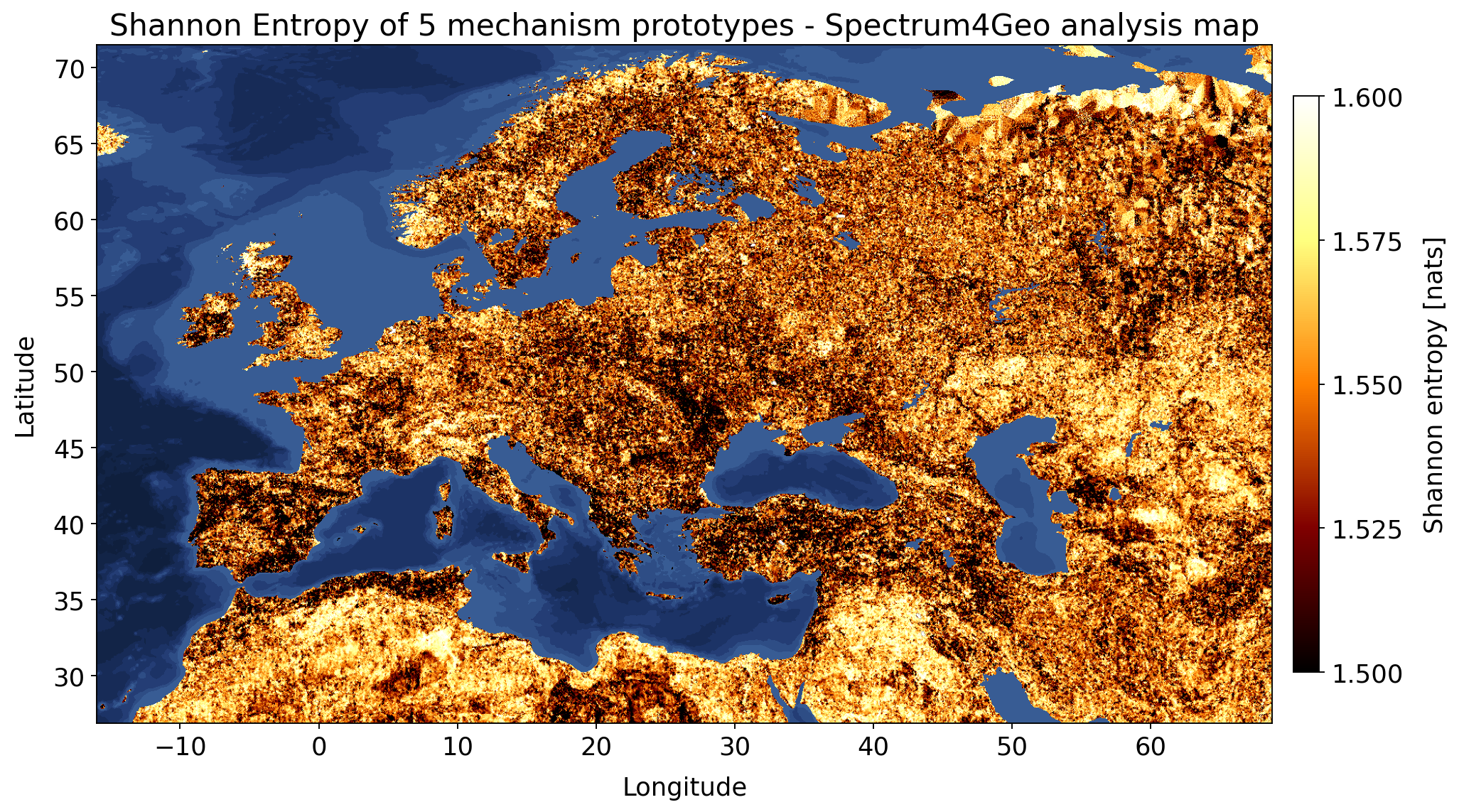}
    \caption{Cosine similarities to five sound-production-mechanism prototypes
    - Syrinx (birds), vocal sac (frogs), stridulation (insects),
    echolocation (bats) and larynx (rest of mammals). 
    Bright tiles host all five mechanisms in balanced proportion (acoustically diverse), dark tiles are dominated by one. Marine
    bathymetry from \cite{naturalearth}.}
    \label{fig:acoustic-complexity}
\end{figure}

  \section{Discussion}
A key insight of this work is that \textbf{BiggerGeoSound} is valuable not only because of its scale, but because it combines geotagged audio, broad ecological coverage, and rich iNaturalist metadata. Its taxonomic, observer, and geographic annotations enable controlled analyses beyond retrieval, including continent- and taxon-specific evaluation, recording bias, seasonal effects, habitat structure, and fine-grained biodiversity patterns. BiggerGeoSound therefore serves both as a benchmark and as a foundation for studying how acoustic, ecological, and geographic factors interact.

\textbf{Spectrum4Geo} shows that these acoustic-geographic patterns can be exploited with a simple bi-modal design that does not rely on textual metadata, with its chunking strategy adding gains especially for long recordings.

Together, BiggerGeoSound and Spectrum4Geo show that sound-driven cross-view geo-localization can support ecological-scale soundscape mapping beyond retrieval. The invasive-species and sister-species experiments suggest that Spectrum4Geo captures implicit links between overhead imagery, habitats, and acoustic sources, enabling practical biodiversity-related mapping tasks.


\noindent \textbf{Limitations.}
However, the maps should be interpreted as habitat- and soundscape-similarity maps rather than range-limited occurrence predictions. While core areas often align well with known distributions, environmentally similar regions outside the documented range may also be highlighted. These off-range activations may reflect transferable habitat cues, but they do not provide comprehensive or area-wide evidence of species presence.
BiggerGeoSound also inherits citizen-science biases: recordings are typically focal rather than ambient, and effort concentrates in North America and Europe, lowering region-wise recall for Africa and Oceania (Table~\ref{tab:biggergeosound_regionwise}).

\noindent \textbf{Future work.}
Several directions remain open for future work. One natural extension is multi-scale soundscape mapping across different zoom levels and spatial resolutions. While this would increase the computational cost, hierarchical retrieval, embedding caching, or approximate similarity search could make such analyses more tractable. Another promising direction is to extend classical vision-based cross-view geo-localization with audio, for example through tri-modal datasets that pair audio with street-level and satellite imagery. Such datasets would allow us to test whether acoustic cues improve predictions beyond what vision alone can provide.
More broadly, future work could also move beyond the combination of street-view imagery and audio by departing from the cross-view paradigm entirely, for example through audio-only geo-localization without relying on overhead imagery.
  \vspace*{-2.25em}
  {
    \small
    \bibliographystyle{ieeenat_fullname}
    \bibliography{main}
  }
}{%
  \setcounter{page}{11}
  \setcounter{figure}{7}
  \setcounter{table}{8}
  \setcounter{equation}{2}
}

\ifbool{gen_apdx}{%
  \clearpage
  \appendix
  \section{Appendix - Dataset Details}
\label{app:dataset_details}

\renewcommand{\arraystretch}{1.117525}

\subsection{Continental Distribution and Assignment}
\label{app:continental_distribution}

Each sample was assigned to a continent based on the classification scheme from~\cite{WorldContinents2023}. Samples located outside the defined continental polygons were automatically assigned to the nearest continent within a 300\,km boundary. Samples that remain beyond this threshold, as well as samples assigned to Antarctica, are excluded from the dataset. The resulting continental breakdown per split is shown in Table~\ref{tab:biggergeosound_continents}. A more detailed breakdown by hemisphere and climate zone is provided in Figure~\ref{fig:temporal_climate_seasonal}.

\begin{table}[ht]
    \centering
    \caption{BiggerGeoSound: Samples per continent and split.}
  \label{tab:biggergeosound_continents}
  \footnotesize
  \setlength{\tabcolsep}{4.05pt}
  \begin{NiceTabular}{lrrrrIl}[custom-line = {letter = I, tikz = dashed}]
  \toprule
  \textbf{Continent} & \textbf{Total} & \textbf{Train} & \textbf{Val} & \textbf{Test} & \textbf{\textcolor{red!60!black}{\hphantom{.}Unassigned}} \\
  \midrule
  Africa        & 30,692 & 25,544 & 482 & 821\hphantom{.} & \hphantom{.}\textcolor{red!60!black}{3,845} \\
  Asia          & 135,832 & 120,457 & 807 & 1,560\hphantom{.} & \hphantom{.}\textcolor{red!60!black}{13,008} \\
  Australia     & 65,367 & 52,437 & 754 & 1,475\hphantom{.} & \hphantom{.}\textcolor{red!60!black}{10,701} \\
  Europe        & 412,610 & 398,036 & 981 & 2,033\hphantom{.} & \hphantom{.}\textcolor{red!60!black}{11,560} \\
  N. America & 737,886 & 708,356 & 924 & 2,059\hphantom{.} & \hphantom{.}\textcolor{red!60!black}{26,547} \\
  Oceania       & 15,812 & 11,554 & 291 & 568\hphantom{.} & \hphantom{.}\textcolor{red!60!black}{3,399} \\
  S. America & 77,623 & 68,857 & 761 & 1,484\hphantom{.} & \hphantom{.}\textcolor{red!60!black}{6,521} \\
  \midrule
  \textbf{Total} & \textbf{1,475,822} & \textbf{1,385,241} & \textbf{5,000} & \textbf{10,000}\hphantom{.} & \hphantom{.}\textbf{\textcolor{red!60!black}{75,581}} \\
  \bottomrule
  \end{NiceTabular}
  \end{table}

\subsection{Temporal, Climatic, and Seasonal Biases}
\label{app:temporal_climate}

Figure~\ref{fig:temporal_climate_seasonal} further characterizes the dataset along temporal and climatic dimensions. All plots show sample counts. The temporal and seasonal analyses (top-left and right panels) exclude Freesound, as it does not provide recording dates; the climate zone breakdown (bottom-left) includes all sources.

The top-left panel shows the recording effort over years for iNaturalist, YFCC100M, and aporee. The number of recordings has grown exponentially since the early 2000s, with a sharp increase after 2015. Each recording is assigned to a climate zone based on the absolute latitude of its location: 
tropical ($\leq 23.5^{\circ}$), subtropical ($23.5^{\circ}$-$35^{\circ}$), temperate ($35^{\circ}$-$66.5^{\circ}$), and polar ($> 66.5^{\circ}$). The bottom-left panels reveal a strong \textit{climate zone bias}: the Northern Hemisphere is dominated by temperate recordings (962,493 samples), while in the Southern Hemisphere subtropical regions contribute most (72,185 samples). The polar zones are sparsely represented in both hemispheres.

The right panel reveals a pronounced \textit{seasonal bias} across continents, showing sample counts per month. The global recording peak occurs during the Northern Hemisphere breeding season (March-June), driven primarily by North America and Europe. For Southern Hemisphere continents, this peak is shifted: Australia shows elevated recording activity around September-November, corresponding to the austral spring breeding season. 

\begin{figure*}[ht]
    \centering
    \includegraphics[width=0.97\linewidth]{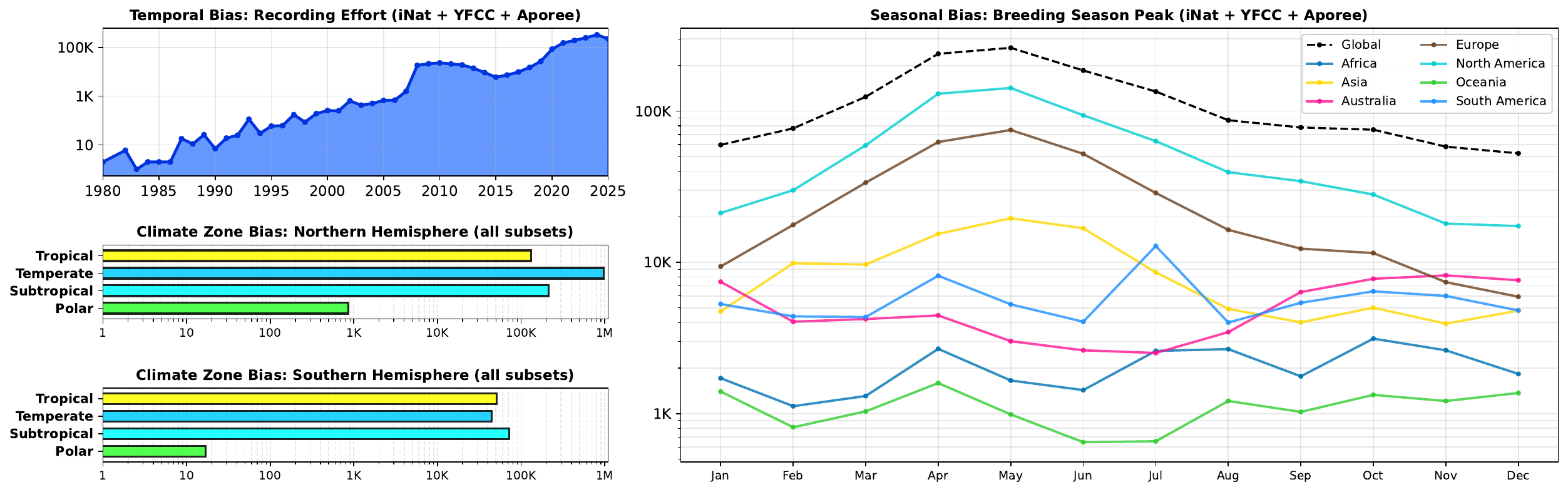}
    \caption{BiggerGeoSound: Temporal, climatic, and seasonal biases. Top left: recording effort over years. Bottom left: climate zone distribution by hemisphere, showing sample counts per zone. Right: seasonal recording distribution per continent, with a breeding-season peak in Northern Hemisphere spring and a shifted peak for Southern Hemisphere continents. Freesound is excluded from the temporal and seasonal analysis because its metadata only contains the upload date, not the actual recording date.}
    \label{fig:temporal_climate_seasonal}
\end{figure*}

\subsection{Species Diversity and Taxonomic Composition}
\label{app:species_diversity}

A direct consequence of the stratified sampling is a substantially higher species diversity in the evaluation splits compared to the training set. As shown in the left panel of Figure~\ref{fig:species_diversity}, the iNaturalist data exhibits a low global diversity ratio of 0.0141 (unique species per sample), while the validation and test splits achieve ratios between 0.18 and 0.47 per continent\,-\,an increase of one to two orders of magnitude. This ensures that evaluation captures a broad taxonomic range rather than being dominated by a few common species.

The right panel of Figure~\ref{fig:species_diversity} shows the sample counts of the 20 most frequent taxonomic orders across all iNaturalist samples. The subset is strongly dominated by songbirds ($\sim$733k samples) and frogs ($\sim$112k), followed by woodpeckers, true bugs and grasshoppers \& crickets, each contributing $\sim$40k samples. This taxonomic breakdown provides a basis for future investigations into how order-level composition and species diversity in the evaluation data affect retrieval and localization performance.

\begin{figure*}[ht]
    \centering
    \includegraphics[width=0.97\linewidth]{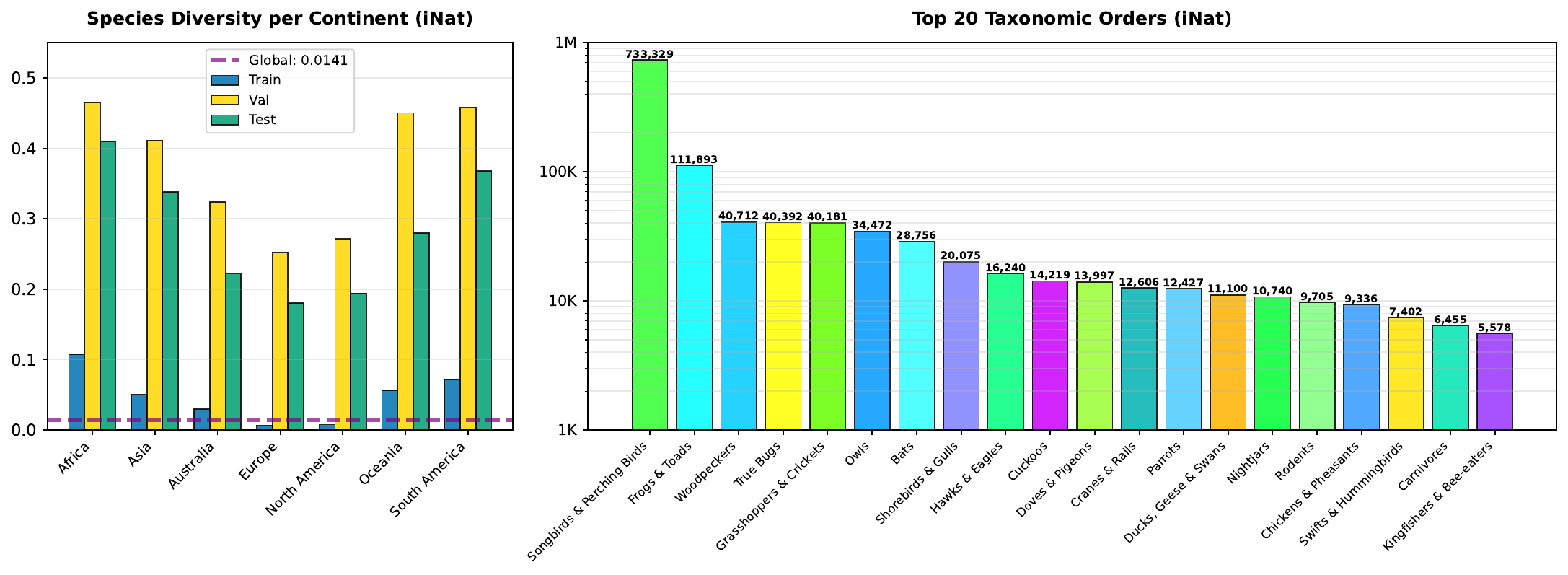}
    \caption{Species diversity and taxonomic composition of the iNaturalist subset in BiggerGeoSound. Left: Diversity ratio (unique species / number of samples) per continent and split. The stratified sampling yields substantially higher diversity in validation and test splits compared to the training set (dashed line: global average, including the unassigned samples). Right: The 20 most frequent taxonomic orders shown by sample count.}
    \label{fig:species_diversity}
\end{figure*}

\section{Data Splitting Protocol}
\label{app:geo_splitting}
\label{app:sampling_details}

\paragraph{Observer partition.}
The split is defined at the level of observers rather than individual recordings. A set of evaluation observers is selected, and every recording contributed by such an observer is assigned to the evaluation splits: all recordings of the remaining observers form the candidate training pool. Only iNaturalist is eligible for evaluation, since it is the sole source that provides observer identity and taxonomic metadata. iNaturalist recordings whose observer cannot be resolved are not part of the dataset. Freesound, Aporee, and YFCC100M contribute to training only.

\paragraph{Eligibility cap.}
Only observers with at most $K=5$ recordings are eligible for evaluation. This prevents a small number of prolific contributors from dominating the evaluation splits, at the cost of shifting the evaluation towards occasional recordists.

\paragraph{Stratification.}
Each eligible recording is assigned a combined label of its continent and one of the five most frequent \texttt{iconic\_taxon\_name} categories (e.g., ``Europe$\mid$Aves''), yielding 35 strata. The target is an approximately equal number of recordings per stratum. Strata whose candidates cluster in a single area may remain underfilled, unfulfilled quotas are then redistributed across the remaining strata in round-robin fashion until the target counts are reached.

\paragraph{Footprint criterion.}
Each recording defines the center of a satellite-image footprint. We use a fixed side length of $1024 \times 0.6\,\text{m} = 614.4\,\text{m}$, corresponding to one $1024 \times 1024$ tile at Bing zoom level~18. 

Within the evaluation splits the footprint serves as a minimum separation radius, so that no two evaluated recordings are closer than one tile side. Between the evaluation splits and the training set we use the stricter tile-overlap form of the criterion: a training recording is removed if its tile overlaps that of an evaluated recording in both directions, that is if $|\Delta x| < 614.4\,\text{m}$ and $|\Delta y| < 614.4\,\text{m}$ in a local equirectangular projection. 

\paragraph{Resulting splits.}
Test contains 10,000 and validation 5,000 recordings. Neither shares an observer or a satellite tile with the training set. Beyond the radius-based buffer, the tile criterion removes a further 14,212 training recordings, 6,039 from iNaturalist and 8,173 from the other sources, leaving 1,385,241 recordings for training. 

The remaining 75,581 recordings are not assigned to any split: they either fall inside the buffer or belong to evaluation observers whose catalogues exceed the target split sizes.

\section{Comparison of Splitting Protocols}
\label{app:split_comparison}

We compare the protocol used in the main paper against two alternatives on the same underlying data (see Section~\ref{sec:split_strategies} for the exact base populations), all of them drawing validation and test from iNaturalist only. The \emph{naive} protocol still stratifies the evaluation splits by continent and taxon, but enforces the footprint criterion only within each evaluation split and not between evaluation and training. The \emph{GeoSound-style} holdout follows the strategy of the comparison works~\cite{psm, sat2sound} and holds out geographic cells. 

The first three columns of Table~\ref{tab:split_comparison} report how often a test recording shares its satellite tile with a training recording. Under the naive protocol this is the common case even at the finest resolution. The GeoSound-style holdout reduces the effect but does not remove it: a held-out cell spans roughly 11~km, so training recordings just across its boundary still fall inside the 614~m tile of a test recording near the edge. Our protocol eliminates it at zoom levels~18 and~19 by construction. At zoom level~14 a residual overlap of 91.76\% remains, because a tile then covers roughly 9.8~km and a buffer of that size would remove about half of the training data. Results at that resolution should therefore be read as an upper bound.

The last column of Table~\ref{tab:split_comparison} reports the observer overlap between test and training. Besides spatial proximity, we identified observer identity as a second plausible leakage channel and account for it in our splits. Which of the two channels contributes more is not investigated here.

Beyond the two channels, our protocol is balanced across continents and stratified over the most frequent taxa, which permits a per-continent and per-taxon evaluation in which the aggregate is not dominated by frequent species in well covered regions. The GeoSound-style holdout, in contrast, yields strongly clustered test sets, so that an incorrect retrieval often falls on an immediate neighbour and the resulting distance errors are held artificially small. Retrieval results for all three protocols are reported in Section~\ref{sec:split_strategies}.

\begin{table}[ht!]
\centering
\footnotesize
\caption{Leakage channels of the three splitting protocols. Left: share of test recordings that share a satellite tile with at least one training recording, by Bing zoom level. Right: share of test recordings whose observer also appears in the training set. Lower is better throughout.}
\label{tab:split_comparison}
\setlength{\tabcolsep}{4pt}
\begin{tabularx}{\linewidth}{l|YYY|Y}
\hline
 & \multicolumn{3}{c|}{Shared tile} & Shared \\
Protocol & z19 & z18 & z14 & observer \\
\hline
Naive & 62.42\% & 71.29\% & 96.73\% & 87.71\% \\
GeoSound-style~\cite{psm} & \hphantom{0}2.73\% & \hphantom{0}9.68\% & 96.92\% & 87.43\% \\
Ours & \textbf{\hphantom{0}0.00\%} & \textbf{\hphantom{0}0.00\%} & \textbf{91.76\%} & \textbf{\hphantom{0}0.00\%} \\
\hline
\end{tabularx}
\end{table}

\section{Data and Code Availability}
\label{app:availability}
Our code is released at \url{https://github.com/Strolchii/Spectrum4Geo} under the MIT license. Model weights are derived from DINOv3 and released under the DINOv3 license. The dataset is released under CC~BY-NC~4.0 as metadata (iNaturalist observation IDs, coordinates, taxonomy, per-recording licenses and split assignments) with download scripts. The released split assignments allow the exact train, validation and test splits used in this work to be reconstructed. Audio remains under the licenses of its source platforms, and recordings removed from these platforms after our collection date may no longer be retrievable. Satellite imagery is not redistributed.

\section{Audio Preprocessing Details}
\label{app:audio_preprocessing}

The audio data samples are resampled at 48 kHz to capture frequencies up to 24 kHz and converted into 128-band mel-spectrograms.
During our initial experiments, we found that a subset of audio files exhibited an unusual stereo format, where one channel is the inverted version of the other. This issue was present in samples from Aporee, Freesound, and iNat. A naive average of both channels would cancel the signal almost entirely in these cases. To prevent corrupted spectrograms, these cases were detected using the Pearson correlation and corrected by retaining only the right channel prior to mono conversion. The mel-spectrograms are stored without colormaps and have viridis applied during training and validation at the chunk level. This keeps the stored data compact and allows the colormap to be changed without recomputing the spectrograms.

\section{Soundscape Mapping Details}
\label{app:soundscape-mapping}
Utilizing the multimodal embedding space of Spectrum4Geo, we create large-scale soundscape maps for arbitrary regions. We first fix the taxonomic identity of interest. The reference audio pool is filtered on the corresponding scientific and common names. 
The resulting prototype reflects a single biological concept rather than a mixture. 

Since our target area is Europe, we additionally restrict the reference set to recordings made on the European continent. Samples from other continents are dropped as they would only dilute the per-region prototype without contributing useful local context. From this species-restricted European subset we retrieve the top~$k$ samples by querying the associated captions with a LaBSE sentence encoder~\cite{feng2022language}. LaBSE is chosen because the captions in SoundingEarth, GeoSound, and our extended BiggerGeoSound dataset are not exclusively in English; we observed, for instance, German captions. Other models could be used and translation would be possible, but at the cost of language-specific nuances. We fill the text prompt with a description of the species' natural habitat, which ranks the available recordings such that genuine field samples are preferred over those captured in zoos, in private captivity, or in other unrepresentative settings.
Restricting the reference pool to Europe is particularly important because many species occupy substantially different ecological niches across continents. A species that inhabits dense forests in Europe may occur in open grasslands or agricultural regions elsewhere. Mixing such recordings would therefore introduce habitat-specific acoustic characteristics that are unrelated to the target region and could blur the resulting prototype. By limiting the pool geographically, we encourage the prototype to represent the acoustic manifestation of the species within the environmental conditions that are relevant for our mapping task.

The query side consists of satellite images of the region of interest. We use Bing imagery at zoom level~14, which corresponds to a ground sampling distance of approximately~9.55~m. The choice of this zoom level is driven by the soundscape mapping use case rather than by retrieval performance, which is inflated at this zoom level by residual tile overlap. A lower zoom level captures more area per tile, which is informative for soundscape mapping. The surroundings of a recording site, for example the nature around an isolated building or the urban context around a city park, carry as much signal as the spot itself. A wider angle tile encodes this context directly. The lower zoom also reduces the total number of tiles for which we have to extract embeddings, keeping the map computation tractable.
For each of the retrieved top~$k$ reference samples we first average its audio chunk embeddings into a single per-sample embedding.

The $k$ per-sample embeddings are then aggregated into one prototype using a weighted mean. Closer text query matches receive a higher weight via a softmax over the LaBSE distances.
We additionally discard references whose similarity vector is least discriminative across the target region, since uniformly matching references carry little spatial signal.

The resulting prototype is $\ell_2$-normalized and compared using the dot product with the likewise normalized satellite tile embeddings of the target area. 
Empty cells inside the target polygon (missing tiles or narrow coastlines) are filled via a KNN scheme: each gap is sampled from a Gaussian centered on the local mean of its four nearest data cells with the local standard deviation scaled by a noise factor $\eta=0.5$. Plotting these similarities spatially as a heatmap yields the final soundscape map. 

For Figure~\mref{fig:acoustic-complexity} the pipeline is extended to five mechanism prototypes - Syrinx (Aves), vocal sac (Anura), stridulation (Orthoptera + Hemiptera), echolocation (Chiroptera) and laryngeal vocalization (other mammals) - each computed as the chunk-weighted mean of 300 European iNaturalist recordings randomly sampled from the corresponding taxonomic group in the BiggerGeoSound dataset; the resulting five per-tile similarities are softmax-sharpened ($\tau = 8$) and reduced to a single Shannon entropy score.

\section{Additional Retrieval Results}
\label{app:add_retrieval}

This section complements the aggregated GSD comparison of the main paper with the per-continent and continent-balanced results of all the remaining experiments. As in Table~\ref{tab:biggergeosound_continent}, per-continent retrieval tables use a continent-restricted gallery and do not aggregate to the global results, whereas RegionWiseRecall and Recall$_{cb}$ use the full reference gallery.

\begin{table}[!ht]
\centering
\footnotesize
\caption{Per-continent performance of our method on the BiggerGeoSound dataset at 0.60~$\sfrac{\mathrm{m}}{\mathrm{px}}$ GSD (40 epochs). Samples denotes the number of evaluation samples per region; MeanErr in km.}
\label{tab:continent_060}
\begin{tabularx}{\linewidth}{l|>{\centering\arraybackslash}p{0.95cm}|>{\centering\arraybackslash}p{0.6cm}*{5}{Y}}
\hline
Continent & Samples & R@1 & R@5 & R@10 & R@100 & MR & MeanErr \\
\hline
Africa        & \hphantom{0}821 & 2.44 & \hphantom{0}8.77 & 15.23 & 50.91 & \hphantom{0}94 & 1972.35 \\
Asia          & 1560 & 1.73 & \hphantom{0}7.63 & 13.21 & 47.24 & 114 & 2406.15 \\
Australia     & 1475 & 1.42 & \hphantom{0}6.10 & 10.24 & 41.02 & 154 & \hphantom{0}900.40 \\
Europe        & 2033 & 1.28 & \hphantom{0}5.85 & \hphantom{0}9.94 & 37.97 & 191 & 1015.75 \\
North A.      & 2059 & 4.57 & 13.84 & 20.25 & 54.44 & \hphantom{0}80 & 1137.80 \\
Oceania       & \hphantom{0}568 & 2.29 & \hphantom{0}7.75 & 11.62 & 54.05 & \hphantom{0}83 & 1969.09 \\
South A.      & 1484 & 1.21 & \hphantom{0}6.00 & \hphantom{0}9.70 & 38.14 & 172 & 2230.49 \\
\hline
\end{tabularx}
\end{table}

\begin{table}[!ht]
\centering
\footnotesize
\caption{Continental evaluation of our method on the BiggerGeoSound dataset at 0.60~$\sfrac{\mathrm{m}}{\mathrm{px}}$ GSD (40 epochs). We report the per-continent RegionWiseRecall (Eq.~\mref{eq:recal_rw}) and the continent-balanced average Recall$_{cb}$ (Eq.~\mref{eq:recal_cb}). Samples denotes the number of valid evaluation samples per region.}
\label{tab:regionwise_060}
\begin{tabularx}{\linewidth}{l|>{\centering\arraybackslash}p{0.95cm}|>{\centering\arraybackslash}p{1.1cm}*{3}{Y}}
\hline
Continent & Samples & $\text{R}_{rw}$@1 & $\text{R}_{rw}$@5 & $\text{R}_{rw}$@10 & $\text{R}_{rw}$@50 \\
\hline
Africa        & \hphantom{0}821 & 37.76 & 65.65 & 77.10 & 95.01 \\
Asia          & 1560 & 58.53 & 78.08 & 86.03 & 96.73 \\
Australia     & 1475 & 66.03 & 80.14 & 85.56 & 94.85 \\
Europe        & 2033 & 67.39 & 81.95 & 86.33 & 94.25 \\
North A.      & 2059 & 81.11 & 90.00 & 92.37 & 97.13 \\
Oceania       & \hphantom{0}568 & 36.62 & 61.44 & 71.30 & 89.79 \\
South A.      & 1484 & 51.75 & 80.12 & 87.67 & 97.57 \\
\hline
\hline
\rowcolor{yellow!15}
Continent & Samples & $\text{R}_{cb}$@1 & $\text{R}_{cb}$@5 & $\text{R}_{cb}$@10 & $\text{R}_{cb}$@50 \\
\hline
\rowcolor{yellow!15}
Overall & 10000 & 57.03 & 76.77 & 83.77 & 95.05 \\
\hline
\end{tabularx}
\end{table}

\FloatBarrier
Specifically, we provide in the appendix the full results for the BiggerGeoSound resolutions ($0.60$ and $9.55$~$\sfrac{\mathrm{m}}{\mathrm{px}}$) as well as for the GeoSound and SoundingEarth datasets. The corresponding breakdown for the $0.3$~$\sfrac{\mathrm{m}}{\mathrm{px}}$ GSD run is already provided in the main paper (Tables~\mref{tab:biggergeosound_continent} and~\mref{tab:biggergeosound_regionwise}).

\begin{table}[!ht]
\centering
\footnotesize
\caption{Per-continent performance of our method on the BiggerGeoSound dataset at 9.55~$\sfrac{\mathrm{m}}{\mathrm{px}}$ GSD (40 epochs). Samples denotes the number of evaluation samples per region; MeanErr in km.}
\label{tab:continent_955}
\begin{tabularx}{\linewidth}{l|>{\centering\arraybackslash}p{0.95cm}|>{\centering\arraybackslash}p{0.6cm}*{5}{Y}}
\hline
Continent & Samples & R@1 & R@5 & R@10 & R@100 & MR & MeanErr \\
\hline
Africa        & \hphantom{0}821 & 1.71 & \hphantom{0}6.33 & 10.35 & 46.53 & 122 & 2018.95 \\
Asia          & 1560 & 1.47 & \hphantom{0}6.60 & 10.06 & 44.49 & 128 & 2431.73 \\
Australia     & 1475 & 1.29 & \hphantom{0}4.95 & \hphantom{0}9.56 & 38.51 & 176 & \hphantom{0}873.57 \\
Europe        & 2033 & 1.03 & \hphantom{0}4.28 & \hphantom{0}7.58 & 31.82 & 248 & 1021.34 \\
North A.      & 2059 & 3.69 & 11.51 & 17.44 & 52.89 & \hphantom{0}88 & 1133.47 \\
Oceania       & \hphantom{0}568 & 1.94 & \hphantom{0}8.27 & 12.68 & 55.99 & \hphantom{0}77 & 1574.51 \\
South A.      & 1484 & 1.28 & \hphantom{0}3.77 & \hphantom{0}6.94 & 34.91 & 186 & 2200.86 \\
\hline
\end{tabularx}
\end{table}

\FloatBarrier
Note that for GeoSound and SoundingEarth we use the train/val/test splits from~\cite{psm}, to ensure a fair and directly comparable evaluation against prior approaches. These are the same splits underlying the comparison with prior work in the main paper. Our observer-level protocol is not applied to these datasets, since only the iNaturalist recordings provide observer identity.

\FloatBarrier

\begin{table}[!ht]
\centering
\footnotesize
\caption{Continental evaluation of our method on the BiggerGeoSound dataset at 9.55~$\sfrac{\mathrm{m}}{\mathrm{px}}$ GSD (40 epochs). We report the per-continent RegionWiseRecall (Eq.~\mref{eq:recal_rw}) and the continent-balanced average Recall$_{cb}$ (Eq.~\mref{eq:recal_cb}). Samples denotes the number of valid evaluation samples per region.}
\label{tab:regionwise_955}
\begin{tabularx}{\linewidth}{l|>{\centering\arraybackslash}p{0.95cm}|>{\centering\arraybackslash}p{1.1cm}*{3}{Y}}
\hline
Continent & Samples & $\text{R}_{rw}$@1 & $\text{R}_{rw}$@5 & $\text{R}_{rw}$@10 & $\text{R}_{rw}$@50 \\
\hline
Africa        & \hphantom{0}821 & 35.32 & 59.07 & 71.13 & 91.35 \\
Asia          & 1560 & 54.23 & 74.49 & 82.18 & 95.19 \\
Australia     & 1475 & 69.15 & 82.44 & 86.58 & 95.32 \\
Europe        & 2033 & 68.03 & 81.31 & 85.19 & 94.10 \\
North A.      & 2059 & 83.29 & 90.72 & 93.25 & 97.72 \\
Oceania       & \hphantom{0}568 & 36.97 & 62.50 & 70.25 & 87.32 \\
South A.      & 1484 & 54.99 & 78.50 & 86.39 & 96.50 \\
\hline
\hline
\rowcolor{yellow!15}
Continent & Samples & $\text{R}_{cb}$@1 & $\text{R}_{cb}$@5 & $\text{R}_{cb}$@10 & $\text{R}_{cb}$@50 \\
\hline
\rowcolor{yellow!15}
Overall & 10000 & 57.43 & 75.58 & 82.14 & 93.93 \\
\hline
\end{tabularx}
\end{table}

\begin{table}[!ht]
\centering
\footnotesize
\caption{Per-continent performance of our method on GeoSound (Bing, 0.60~$\sfrac{\mathrm{m}}{\mathrm{px}}$ GSD, 25 epochs). Samples denotes the number of evaluation samples per region; MeanErr in km.}
\label{tab:continent_geosound}
\begin{tabularx}{\linewidth}{l|>{\centering\arraybackslash}p{0.95cm}|>{\centering\arraybackslash}p{0.6cm}*{5}{Y}}
\hline
Continent & Samples & R@1 & R@5 & R@10 & R@100 & MR & MeanErr \\
\hline
Africa        & \hphantom{0}143 & \hphantom{0}2.10 & 10.49 & 13.29 & 90.91 & \hphantom{0}46 & \hphantom{0}535.32 \\
Asia          & \hphantom{0}703 & \hphantom{0}1.28 & \hphantom{0}4.55 & \hphantom{0}9.53 & 51.07 & \hphantom{0}96 & 1545.25 \\
Australia     & \hphantom{0}511 & \hphantom{0}2.15 & \hphantom{0}7.24 & 16.63 & 59.30 & \hphantom{0}68 & \hphantom{0}173.84 \\
Europe        & 5178 & \hphantom{0}0.70 & \hphantom{0}2.63 & \hphantom{0}4.81 & 24.18 & 414 & \hphantom{0}751.03 \\
North A.      & 2922 & \hphantom{0}0.62 & \hphantom{0}3.49 & \hphantom{0}5.95 & 32.92 & 215 & 1566.41 \\
Oceania       & \hphantom{0}237 & \hphantom{0}2.11 & \hphantom{0}8.02 & 10.55 & 62.03 & \hphantom{0}73 & 2425.37 \\
South A.      & \hphantom{0}306 & \hphantom{0}2.94 & 11.44 & 20.59 & 83.33 & \hphantom{0}34 & 1295.87 \\
\hline
\end{tabularx}
\end{table}

\begin{table}[!ht]
\centering
\footnotesize
\caption{Continental evaluation of our method on GeoSound (Bing, 0.60~$\sfrac{\mathrm{m}}{\mathrm{px}}$ GSD, 25 epochs). We report the per-continent RegionWiseRecall (Eq.~\mref{eq:recal_rw}) and the continent-balanced average Recall$_{cb}$ (Eq.~\mref{eq:recal_cb}). Samples denotes the number of valid evaluation samples per region.}
\label{tab:regionwise_geosound}
\begin{tabularx}{\linewidth}{l|>{\centering\arraybackslash}p{0.95cm}|>{\centering\arraybackslash}p{1.1cm}*{3}{Y}}
\hline
Continent & Samples & $\text{R}_{rw}$@1 & $\text{R}_{rw}$@5 & $\text{R}_{rw}$@10 & $\text{R}_{rw}$@50 \\
\hline
Africa        & \hphantom{0}143 & 44.06 & 59.44 & 63.64 & 76.92 \\
Asia          & \hphantom{0}703 & 24.61 & 48.79 & 59.60 & 83.07 \\
Australia     & \hphantom{0}511 & 46.77 & 65.75 & 73.97 & 87.67 \\
Europe        & 5178 & 76.61 & 91.64 & 95.31 & 99.29 \\
North A. & 2922 & 61.88 & 83.37 & 89.56 & 98.19 \\
Oceania       & \hphantom{0}237 & 13.92 & 28.27 & 37.97 & 70.89 \\
South A. & \hphantom{0}306 & 16.99 & 40.52 & 53.27 & 80.39 \\
\hline
\hline
\rowcolor{yellow!15}
Continent & Samples & $\text{R}_{cb}$@1 & $\text{R}_{cb}$@5 & $\text{R}_{cb}$@10 & $\text{R}_{cb}$@50 \\
\hline
\rowcolor{yellow!15}
Overall & 10000 & 40.69 & 59.68 & 67.62 & 85.20 \\
\hline
\end{tabularx}
\end{table}

\begin{table}[!ht]
\centering
\footnotesize
\caption{Per-continent performance of our method on SoundingEarth at 0.20~$\sfrac{\mathrm{m}}{\mathrm{px}}$ GSD (50 epochs). Samples denotes the number of evaluation samples per region; MeanErr in km. The test split contains no South American samples.}
\label{tab:continent_soundingearth}
\begin{tabularx}{\linewidth}{l|>{\centering\arraybackslash}p{0.95cm}|>{\centering\arraybackslash}p{0.6cm}*{5}{Y}}
\hline
Continent & Samples & R@1 & R@5 & R@10 & R@100 & MR & MeanErr \\
\hline
Africa        & \hphantom{00}92 & \hphantom{0}5.43 & 21.74 & 35.87 & 100.00 & \hphantom{0}17 & 464.13 \\
Asia          & 2894 & \hphantom{0}2.07 & \hphantom{0}8.33 & 13.86 & \hphantom{0}47.75 & 114 & 328.93 \\
Australia     & \hphantom{00}55 & \hphantom{0}7.27 & 32.73 & 56.36 & 100.00 & \hphantom{0}\hphantom{0}9 & \hphantom{00}1.35 \\
Europe        & 2309 & \hphantom{0}1.65 & \hphantom{0}6.24 & 11.00 & \hphantom{0}44.69 & 131 & 525.82 \\
North A.      & \hphantom{0}602 & \hphantom{0}1.50 & \hphantom{0}5.98 & 10.80 & \hphantom{0}57.14 & \hphantom{0}76 & 549.13 \\
Oceania       & \hphantom{0}102 & \hphantom{0}0.98 & \hphantom{0}8.82 & 17.65 & \hphantom{0}98.04 & \hphantom{0}28 & 759.25 \\
South A.      & \hphantom{000}0 & - & - & - & - & - & - \\
\hline
\end{tabularx}
\end{table}

\begin{table}[ht!]
\centering
\footnotesize
\caption{Continental evaluation of our method on SoundingEarth at 0.20~$\sfrac{\mathrm{m}}{\mathrm{px}}$ GSD (50 epochs). We report the per-continent RegionWiseRecall (Eq.~\mref{eq:recal_rw}) and the continent-balanced average Recall$_{cb}$ (Eq.~\mref{eq:recal_cb}). Samples denotes the number of valid evaluation samples per region. The test split contains no South American samples.}
\label{tab:regionwise_soundingearth}
\begin{tabularx}{\linewidth}{l|>{\centering\arraybackslash}p{0.95cm}|>{\centering\arraybackslash}p{1.1cm}*{3}{Y}}
\hline
Continent & Samples & $\text{R}_{rw}$@1 & $\text{R}_{rw}$@5 & $\text{R}_{rw}$@10 & $\text{R}_{rw}$@50 \\
\hline
Africa        & \hphantom{00}92 & 30.43 & 46.74 & 58.70 & 73.91 \\
Asia          & 2894 & 93.43 & 95.65 & 96.75 & 99.14 \\
Australia     & \hphantom{00}55 & 40.00 & 56.36 & 67.27 & 90.91 \\
Europe        & 2309 & 85.92 & 95.84 & 97.75 & 99.78 \\
North A. & \hphantom{0}602 & 38.04 & 67.11 & 75.91 & 94.85 \\
Oceania       & \hphantom{0}102 & \hphantom{0}2.94 & \hphantom{0}9.80 & 12.75 & 34.31 \\
South A. & \hphantom{000}0 & - & - & - & - \\
\hline
\hline
\rowcolor{yellow!15}
Continent & Samples & $\text{R}_{cb}$@1 & $\text{R}_{cb}$@5 & $\text{R}_{cb}$@10 & $\text{R}_{cb}$@50 \\
\hline
\rowcolor{yellow!15}
Overall & 6054 & 48.46 & 61.92 & 68.19 & 82.15 \\
\hline
\end{tabularx}
\end{table}

\subsection{Retrieval Results on Different Split Strategies}
\label{sec:split_strategies}
Here we provide the results on the different split strategies we discussed in Appendix~\ref{app:split_comparison}. Beyond the observer-disjoint split with a spatial train-evaluation buffer used in the main paper, we report two further strategies on the BiggerGeoSound data: the \emph{naive} split and a \emph{GeoSound-style} split as described in \cite{psm}. The \emph{naive} split applies the same stratification but does not enforce observer-disjointness and uses no spatial buffer between the training and evaluation splits, while the \emph{GeoSound-style} split holds out entire geographic cells and applies no observer criterion at all. 

All three protocols share the same architecture, hyperparameters and preprocessing. The strongly inflated naive-split numbers relative to the main-paper split quantify the leakage removed by the corrected split.

Both the naive and the GeoSound-style splits were drawn before the observer-level protocol defined the released dataset, from a pre-filtered pool of 1,482,460 recordings. This pool still contains 6,638 iNaturalist recordings without observer information, which the observer-level protocol cannot place and which are not part of the released BiggerGeoSound dataset. They amount to 0.45\% of the training data and do not account for the gap in Table~\ref{tab:naive_gsd}. The counts below report both baselines after restriction to the released dataset. Of the 15,000 GeoSound-style evaluation recordings, 14,966 are part of the released dataset of 1,475,822. Of the remaining 1,460,856 the holdout excludes 2,309, namely 141 iNaturalist recordings left over in a held-out cell after drawing the evaluation splits in the GeoSound manner~\cite{psm} and 2,168 non-iNaturalist recordings falling inside those cells, leaving 1,458,547 for training. The evaluation itself used all 15,000 recordings of that split. Our protocol excludes 90,581 recordings in total, leaving 1,385,241. The naive model was trained for 50 rather than 40 epochs.

\FloatBarrier

\begin{table}[ht!]
\centering
\footnotesize
\caption{Comparison of our method on the BiggerGeoSound dataset with the \emph{naive} split (stratified, without observer-disjointness or spatial buffer) across different ground sampling distances (GSD). All runs use 50 epochs. MedErr and MeanErr are given in km. Best value per column in \textbf{bold}.}
\label{tab:naive_gsd}
\begin{tabular}{c|cccccc}
\hline
GSD $\sfrac{\mathrm{m}}{\mathrm{px}}$ & R@1 & R@5 & R@10 & R@100 & R@10\% & MR \\
\hline
0.30 & 11.10 & 22.18 & 28.40 & 53.96 & 81.50 & 73 \\
0.60 & 11.99 & 24.41 & 30.65 & 56.68 & 84.09 & 57 \\
9.55 & \textbf{13.82} & \textbf{28.99} & \textbf{36.42} & \textbf{62.45} & \textbf{86.11} & \textbf{34} \\
\hline\hline
GSD $\sfrac{\mathrm{m}}{\mathrm{px}}$ & R@1km & R@5km & R@25km & R@200km & MedErr & MeanErr \\
\hline
0.30 & 11.56 & 13.45 & 18.90 & 30.17 & 990.31 & 3900.43 \\
0.60 & 12.38 & 14.16 & 19.69 & 31.47 & 865.59 & 3612.28 \\
9.55 & \textbf{14.39} & \textbf{17.46} & \textbf{23.87} & \textbf{36.05} & \textbf{694.31} & \textbf{3446.93} \\
\hline
\end{tabular}
\end{table}

\begin{table}[!ht]
\centering
\footnotesize
\caption{Per-continent performance of our method on the BiggerGeoSound dataset with the \emph{naive} split (stratified, without observer-disjointness or spatial buffer) at 0.30~$\sfrac{\mathrm{m}}{\mathrm{px}}$ GSD (50 epochs). Samples denotes the number of evaluation samples per region; MeanErr in km.}
\label{tab:naive_continent_030}
\begin{tabularx}{\linewidth}{l|>{\centering\arraybackslash}p{0.95cm}|>{\centering\arraybackslash}p{0.6cm}*{5}{Y}}
\hline
Continent & Samples & R@1 & R@5 & R@10 & R@100 & MR & MeanErr \\
\hline
Africa        & 1432 & \hphantom{0}9.22 & 18.85 & 24.93 & 56.22 & 68 & 1977.74 \\
Asia          & 1508 & 13.59 & 28.32 & 37.14 & 75.46 & 23 & 1395.75 \\
Australia     & 1508 & \hphantom{0}7.36 & 19.63 & 26.46 & 59.55 & 59 & \hphantom{0}709.64 \\
Europe        & 1506 & 17.93 & 32.47 & 39.04 & 67.53 & 26 & \hphantom{0}773.31 \\
North A.      & 1507 & 22.76 & 41.87 & 51.63 & 79.36 & 10 & \hphantom{0}872.29 \\
Oceania       & 1032 & \hphantom{0}5.04 & 13.08 & 19.38 & 54.07 & 89 & 1590.80 \\
South A.      & 1507 & 10.55 & 21.30 & 28.27 & 57.13 & 65 & 1850.81 \\
\hline
\end{tabularx}
\end{table}

\begin{table}[!ht]
\centering
\footnotesize
\caption{Continental evaluation of our method on the BiggerGeoSound dataset with the \emph{naive} split (stratified, without observer-disjointness or spatial buffer) at 0.30~$\sfrac{\mathrm{m}}{\mathrm{px}}$ GSD (50 epochs). Per-continent RegionWiseRecall (Eq.~\ref{eq:recal_rw}) and continent-balanced Recall$_{cb}$ (Eq.~\ref{eq:recal_cb}).}
\label{tab:naive_regionwise_030}
\begin{tabularx}{\linewidth}{l|>{\centering\arraybackslash}p{0.95cm}|>{\centering\arraybackslash}p{1.1cm}*{3}{Y}}
\hline
Continent & Samples & $\text{R}_{rw}$@1 & $\text{R}_{rw}$@5 & $\text{R}_{rw}$@10 & $\text{R}_{rw}$@50 \\
\hline
Africa        & 1432 & 51.12 & 76.89 & 85.96 & 98.39 \\
Asia          & 1508 & 71.82 & 87.47 & 92.64 & 98.34 \\
Australia     & 1508 & 70.89 & 86.21 & 91.18 & 97.81 \\
Europe        & 1506 & 78.15 & 89.58 & 92.96 & 97.81 \\
North A. & 1507 & 83.08 & 92.10 & 94.69 & 98.67 \\
Oceania       & 1032 & 52.23 & 73.45 & 83.82 & 97.00 \\
South A. & 1507 & 60.19 & 85.34 & 91.11 & 98.54 \\
\hline\hline
\rowcolor{yellow!15}
Continent & Samples & $\text{R}_{cb}$@1 & $\text{R}_{cb}$@5 & $\text{R}_{cb}$@10 & $\text{R}_{cb}$@50 \\
\hline
\rowcolor{yellow!15}
Overall & 10000 & 66.78 & 84.43 & 90.34 & 98.08 \\
\hline
\end{tabularx}
\end{table}

\begin{table}[!ht]
\centering
\footnotesize
\caption{Per-continent performance of our method on the BiggerGeoSound dataset with the \emph{naive} split (stratified, without observer-disjointness or spatial buffer) at 0.60~$\sfrac{\mathrm{m}}{\mathrm{px}}$ GSD (50 epochs). Samples denotes the number of evaluation samples per region; MeanErr in km.}
\label{tab:naive_continent_060}
\begin{tabularx}{\linewidth}{l|>{\centering\arraybackslash}p{0.95cm}|>{\centering\arraybackslash}p{0.6cm}*{5}{Y}}
\hline
Continent & Samples & R@1 & R@5 & R@10 & R@100 & MR & MeanErr \\
\hline
Africa        & 1432 & \hphantom{0}8.66 & 19.83 & 27.23 & 58.03 & 60 & 1964.52 \\
Asia          & 1508 & 14.85 & 31.30 & 39.39 & 75.73 & 20 & 1319.36 \\
Australia     & 1508 & \hphantom{0}8.69 & 20.76 & 27.98 & 62.73 & 49 & \hphantom{0}697.33 \\
Europe        & 1506 & 17.73 & 34.53 & 42.83 & 71.12 & 20 & \hphantom{0}745.52 \\
North A.      & 1507 & 24.88 & 45.12 & 54.01 & 80.62 & \hphantom{0}8 & \hphantom{0}839.60 \\
Oceania       & 1032 & \hphantom{0}5.43 & 15.89 & 21.51 & 56.49 & 74 & 1610.05 \\
South A.      & 1507 & 10.62 & 23.42 & 30.86 & 61.58 & 47 & 1786.92 \\
\hline
\end{tabularx}
\end{table}

\begin{table}[!ht]
\centering
\footnotesize
\caption{Continental evaluation of our method on the BiggerGeoSound dataset with the \emph{naive} split (stratified, without observer-disjointness or spatial buffer) at 0.60~$\sfrac{\mathrm{m}}{\mathrm{px}}$ GSD (50 epochs). Per-continent RegionWiseRecall (Eq.~\ref{eq:recal_rw}) and continent-balanced Recall$_{cb}$ (Eq.~\ref{eq:recal_cb}).}
\label{tab:naive_regionwise_060}
\begin{tabularx}{\linewidth}{l|>{\centering\arraybackslash}p{0.95cm}|>{\centering\arraybackslash}p{1.1cm}*{3}{Y}}
\hline
Continent & Samples & $\text{R}_{rw}$@1 & $\text{R}_{rw}$@5 & $\text{R}_{rw}$@10 & $\text{R}_{rw}$@50 \\
\hline
Africa        & 1432 & 53.21 & 78.98 & 87.85 & 98.04 \\
Asia          & 1508 & 73.34 & 87.07 & 91.11 & 98.28 \\
Australia     & 1508 & 74.54 & 86.27 & 90.45 & 97.35 \\
Europe        & 1506 & 78.15 & 89.71 & 92.63 & 97.81 \\
North A. & 1507 & 86.53 & 93.63 & 95.49 & 98.47 \\
Oceania       & 1032 & 54.46 & 79.07 & 85.17 & 96.90 \\
South A. & 1507 & 62.77 & 86.53 & 92.50 & 98.81 \\
\hline\hline
\rowcolor{yellow!15}
Continent & Samples & $\text{R}_{cb}$@1 & $\text{R}_{cb}$@5 & $\text{R}_{cb}$@10 & $\text{R}_{cb}$@50 \\
\hline
\rowcolor{yellow!15}
Overall & 10000 & 69.00 & 85.89 & 90.74 & 97.95 \\
\hline
\end{tabularx}
\end{table}

\begin{table}[!ht]
\centering
\footnotesize
\caption{Per-continent performance of our method on the BiggerGeoSound dataset with the \emph{naive} split (stratified, without observer-disjointness or spatial buffer) at 9.55~$\sfrac{\mathrm{m}}{\mathrm{px}}$ GSD (50 epochs). Samples denotes the number of evaluation samples per region; MeanErr in km.}
\label{tab:naive_continent}
\begin{tabularx}{\linewidth}{l|>{\centering\arraybackslash}p{0.95cm}|>{\centering\arraybackslash}p{0.6cm}*{5}{Y}}
\hline
Continent & Samples & R@1 & R@5 & R@10 & R@100 & MR & MeanErr \\
\hline
Africa        & 1432 &  \hphantom{0}9.78 & 24.51 & 31.84 & 63.62 & 39 & 1795.37 \\
Asia          & 1508 & 16.58 & 36.94 & 48.21 & 81.90 & 12 & 1207.31 \\
Australia     & 1508 &  \hphantom{0}9.81 & 25.73 & 34.81 & 65.19 & 33 &  \hphantom{0}634.54 \\
Europe        & 1506 & 22.71 & 41.43 & 50.13 & 74.77 & 10 &  \hphantom{0}668.98 \\
North A.      & 1507 & 28.20 & 50.37 & 59.32 & 83.54 &  \hphantom{0}5 &  \hphantom{0}755.60 \\
Oceania       & 1032 &  \hphantom{0}5.04 & 16.18 & 23.35 & 58.33 & 66 & 1290.59 \\
South A.      & 1507 & 13.54 & 30.86 & 37.76 & 68.61 & 28 & 1585.40 \\
\hline
\end{tabularx}
\end{table}

\begin{table}[!ht]
\centering
\footnotesize
\caption{Continental evaluation of our method on the BiggerGeoSound dataset with the \emph{naive} split (stratified, without observer-disjointness or spatial buffer) at 9.55~$\sfrac{\mathrm{m}}{\mathrm{px}}$ GSD (50 epochs). Per-continent RegionWiseRecall (Eq.~\ref{eq:recal_rw}) and continent-balanced Recall$_{cb}$ (Eq.~\ref{eq:recal_cb}).}
\label{tab:naive_regionwise}
\begin{tabularx}{\linewidth}{l|>{\centering\arraybackslash}p{0.95cm}|>{\centering\arraybackslash}p{1.1cm}*{3}{Y}}
\hline
Continent & Samples & $\text{R}_{rw}$@1 & $\text{R}_{rw}$@5 & $\text{R}_{rw}$@10 & $\text{R}_{rw}$@50 \\
\hline
Africa        & 1432 & 55.31 & 76.96 & 85.96 & 98.18\\
Asia          & 1508 & 75.07 & 88.53 & 93.10 & 98.54\\
Australia     & 1508 & 76.86 & 87.20 & 91.51 & 98.21\\
Europe        & 1506 & 79.55 & 91.04 & 93.29 & 97.21\\
North A.      & 1507 & 87.52 & 93.83 & 95.69 & 98.67\\
Oceania       & 1032 & 56.59 & 76.26 & 84.11 & 95.25\\
South A.      & 1507 & 66.03 & 86.33 & 91.57 & 98.74\\
\hline\hline
\rowcolor{yellow!15}
Continent & Samples & $\text{R}_{cb}$@1 & $\text{R}_{cb}$@5 & $\text{R}_{cb}$@10 & $\text{R}_{cb}$@50 \\
\hline
\rowcolor{yellow!15}
Overall & 10000 & 70.99 & 85.73 & 90.75 & 97.83\\
\hline
\end{tabularx}
\end{table}

\begin{table}[ht!]
\centering
\footnotesize
\caption{Results on the BiggerGeoSound dataset with the GeoSound-style split across ground sampling distances (40 eps). MedErr and MeanErr in km. Best value per column in \textbf{bold}.}
\label{tab:geosound_gsd}
\begin{tabular}{c|cccccc}
\hline
GSD $\sfrac{\mathrm{m}}{\mathrm{px}}$ & R@1 & R@5 & R@10 & R@100 & R@10\% & MR \\
\hline
0.30 & 1.76 & 7.36 & 12.12 & 45.51 & 83.86 & 128 \\
0.60 & \textbf{2.14} & 7.74 & 12.55 & 46.36 & \textbf{85.64} & 122 \\
9.55 & 2.05 & \textbf{7.79} & \textbf{12.98} & \textbf{46.46} & 84.57 & \textbf{120} \\
\hline\hline
GSD $\sfrac{\mathrm{m}}{\mathrm{px}}$ & R@1km & R@5km & R@25km & R@200km & MedErr & MeanErr \\
\hline
0.30 & 11.15 & 22.95 & 28.21 & 34.89 & 604.80 & 2106.28 \\
0.60 & 10.66 & 22.63 & 27.75 & 36.12 & 607.11 & 2113.54 \\
9.55 & \textbf{11.42} & \textbf{23.83} & \textbf{30.76} & \textbf{38.67} & \textbf{507.02} & \textbf{1894.84} \\
\hline
\end{tabular}
\end{table}

\begin{table}[!ht]
\centering
\footnotesize
\caption{Per-continent performance of our method on the BiggerGeoSound dataset with the GeoSound-style split at 0.30~$\sfrac{\mathrm{m}}{\mathrm{px}}$ GSD (40 epochs). Samples denotes the number of evaluation samples per region; MeanErr in km.}
\label{tab:geosound_continent_030}
\begin{tabularx}{\linewidth}{l|>{\centering\arraybackslash}p{0.95cm}|>{\centering\arraybackslash}p{0.6cm}*{5}{Y}}
\hline
Continent & Samples & R@1 & R@5 & R@10 & R@100 & MR & MeanErr \\
\hline
Africa        & \hphantom{0}111 & 12.61 & 28.83 & 46.85 & \hphantom{0}99.10 & \hphantom{0}11 & 1082.68 \\
Asia          & \hphantom{0}697 & \hphantom{0}3.59 & 12.91 & 21.52 & \hphantom{0}75.18 & \hphantom{0}37 & 1576.44 \\
Australia     & \hphantom{0}171 & \hphantom{0}8.77 & 30.99 & 39.18 & \hphantom{0}88.30 & \hphantom{0}18 & \hphantom{0}753.93 \\
Europe        & 2356 & \hphantom{0}2.12 & \hphantom{0}9.30 & 14.52 & \hphantom{0}51.95 & \hphantom{0}91 & \hphantom{0}761.90 \\
North A.      & 5808 & \hphantom{0}1.70 & \hphantom{0}6.97 & 11.64 & \hphantom{0}45.47 & 129 & \hphantom{0}911.15 \\
Oceania       & \hphantom{00}57 & 15.79 & 43.86 & 68.42 & 100.00 & \hphantom{00}7 & \hphantom{0}381.65 \\
South A.      & \hphantom{0}800 & \hphantom{0}3.12 & \hphantom{0}9.00 & 15.62 & \hphantom{0}58.00 & \hphantom{0}73 & 1460.74 \\
\hline
\end{tabularx}
\end{table}

\begin{table}[!ht]
\centering
\footnotesize
\caption{Continental evaluation of our method on the BiggerGeoSound dataset with the GeoSound-style split at 0.30~$\sfrac{\mathrm{m}}{\mathrm{px}}$ GSD (40 epochs). Per-continent RegionWiseRecall (Eq.~\ref{eq:recal_rw}) and continent-balanced Recall$_{cb}$ (Eq.~\ref{eq:recal_cb}).}
\label{tab:geosound_regionwise_030}
\begin{tabularx}{\linewidth}{l|>{\centering\arraybackslash}p{0.95cm}|>{\centering\arraybackslash}p{1.1cm}*{3}{Y}}
\hline
Continent & Samples & $\text{R}_{rw}$@1 & $\text{R}_{rw}$@5 & $\text{R}_{rw}$@10 & $\text{R}_{rw}$@50 \\
\hline
Africa        & \hphantom{0}111 & 38.74 & 61.26 & 70.27 & 90.09 \\
Asia          & \hphantom{0}697 & 64.71 & 79.34 & 84.22 & 93.97 \\
Australia     & \hphantom{0}171 & 63.74 & 81.29 & 85.96 & 94.15 \\
Europe        & 2356 & 88.45 & 94.91 & 96.56 & 98.73 \\
North A.      & 5808 & 90.44 & 96.61 & 98.14 & 99.86 \\
Oceania       & \hphantom{00}57 & 38.60 & 47.37 & 52.63 & 70.18 \\
South A.      & \hphantom{0}800 & 52.38 & 76.88 & 84.12 & 95.75 \\
\hline\hline
\rowcolor{yellow!15}
Continent & Samples & $\text{R}_{cb}$@1 & $\text{R}_{cb}$@5 & $\text{R}_{cb}$@10 & $\text{R}_{cb}$@50 \\
\hline
\rowcolor{yellow!15}
Overall & 10000 & 62.44 & 76.81 & 81.70 & 91.82 \\
\hline
\end{tabularx}
\end{table}

\begin{table}[!ht]
\centering
\footnotesize
\caption{Per-continent performance of our method on the BiggerGeoSound dataset with the GeoSound-style split at 0.60~$\sfrac{\mathrm{m}}{\mathrm{px}}$ GSD (40 epochs). Samples denotes the number of evaluation samples per region; MeanErr in km.}
\label{tab:geosound_continent_060}
\begin{tabularx}{\linewidth}{l|>{\centering\arraybackslash}p{0.95cm}|>{\centering\arraybackslash}p{0.6cm}*{5}{Y}}
\hline
Continent & Samples & R@1 & R@5 & R@10 & R@100 & MR & MeanErr \\
\hline
Africa        & \hphantom{0}111 & \hphantom{0}8.11 & 18.02 & 30.63 & \hphantom{0}99.10 & \hphantom{0}17 & 1327.43 \\
Asia          & \hphantom{0}697 & \hphantom{0}4.73 & 16.21 & 26.69 & \hphantom{0}78.48 & \hphantom{0}29 & 1383.11 \\
Australia     & \hphantom{0}171 & \hphantom{0}5.85 & 25.73 & 43.27 & \hphantom{0}91.23 & \hphantom{0}15 & \hphantom{0}741.17 \\
Europe        & 2356 & \hphantom{0}2.46 & \hphantom{0}8.83 & 14.39 & \hphantom{0}52.16 & \hphantom{0}92 & \hphantom{0}757.93 \\
North A.      & 5808 & \hphantom{0}2.01 & \hphantom{0}7.58 & 12.12 & \hphantom{0}45.78 & 125 & \hphantom{0}876.10 \\
Oceania       & \hphantom{00}57 & 14.04 & 43.86 & 70.18 & 100.00 & \hphantom{00}7 & \hphantom{0}465.30 \\
South A.      & \hphantom{0}800 & \hphantom{0}1.88 & \hphantom{0}9.38 & 14.38 & \hphantom{0}59.12 & \hphantom{0}72 & 1472.59 \\
\hline
\end{tabularx}
\end{table}

\newpage

\begin{table}[H]
\centering
\footnotesize
\caption{Continental evaluation of our method on the BiggerGeoSound dataset with the GeoSound-style split at 0.60~$\sfrac{\mathrm{m}}{\mathrm{px}}$ GSD (40 epochs). Per-continent RegionWiseRecall (Eq.~\ref{eq:recal_rw}) and continent-balanced Recall$_{cb}$ (Eq.~\ref{eq:recal_cb}).}
\label{tab:geosound_regionwise_060}
\begin{tabularx}{\linewidth}{l|>{\centering\arraybackslash}p{0.95cm}|>{\centering\arraybackslash}p{1.1cm}*{3}{Y}}
\hline
Continent & Samples & $\text{R}_{rw}$@1 & $\text{R}_{rw}$@5 & $\text{R}_{rw}$@10 & $\text{R}_{rw}$@50 \\
\hline
Africa        & \hphantom{0}111 & 39.64 & 58.56 & 66.67 & 83.78 \\
Asia          & \hphantom{0}697 & 68.29 & 81.35 & 86.80 & 95.41 \\
Australia     & \hphantom{0}171 & 63.16 & 82.46 & 88.89 & 95.32 \\
Europe        & 2356 & 88.16 & 94.31 & 95.76 & 98.77 \\
North A.      & 5808 & 90.74 & 96.85 & 98.21 & 99.72 \\
Oceania       & \hphantom{00}57 & 36.84 & 50.88 & 52.63 & 75.44 \\
South A.      & \hphantom{0}800 & 58.00 & 78.00 & 85.75 & 96.12 \\
\hline\hline
\rowcolor{yellow!15}
Continent & Samples & $\text{R}_{cb}$@1 & $\text{R}_{cb}$@5 & $\text{R}_{cb}$@10 & $\text{R}_{cb}$@50 \\
\hline
\rowcolor{yellow!15}
Overall & 10000 & 63.55 & 77.49 & 82.10 & 92.08 \\
\hline
\end{tabularx}
\end{table}

\begin{table}[H]
\centering
\footnotesize
\caption{Per-continent performance of our method on the BiggerGeoSound dataset with the GeoSound-style split at 9.55~$\sfrac{\mathrm{m}}{\mathrm{px}}$ GSD (40 epochs). Samples denotes the number of evaluation samples per region; MeanErr in km.}
\label{tab:geosound_continent}
\begin{tabularx}{\linewidth}{l|>{\centering\arraybackslash}p{0.95cm}|>{\centering\arraybackslash}p{0.6cm}*{5}{Y}}
\hline
Continent & Samples & R@1 & R@5 & R@10 & R@100 & MR & MeanErr \\
\hline
Africa        & \hphantom{0}111 & 11.71 & 36.94 & 49.55 & 100.00 & \hphantom{0}11 & \hphantom{0}957.16 \\
Asia          & \hphantom{0}697 & \hphantom{0}3.44 & 17.50 & 27.12 & \hphantom{0}77.33 & \hphantom{0}32 & 1377.61 \\
Australia     & \hphantom{0}171 & \hphantom{0}6.43 & 23.98 & 35.67 & \hphantom{0}92.98 & \hphantom{0}20 & \hphantom{0}658.52 \\
Europe        & 2356 & \hphantom{0}2.55 & \hphantom{0}8.49 & 14.18 & \hphantom{0}48.68 & 108 & \hphantom{0}747.42 \\
North A.      & 5808 & \hphantom{0}1.62 & \hphantom{0}7.13 & 12.22 & \hphantom{0}46.81 & 117 & \hphantom{0}800.14 \\
Oceania       & \hphantom{00}57 & 14.04 & 43.86 & 66.67 & 100.00 & \hphantom{00}7 & \hphantom{0}342.78 \\
South A.      & \hphantom{0}800 & \hphantom{0}3.38 & \hphantom{0}9.50 & 14.12 & \hphantom{0}52.38 & \hphantom{0}94 & 1400.18 \\
\hline
\end{tabularx}
\end{table}

\begin{table}[H]
\centering
\footnotesize
\caption{Continental evaluation of our method on BiggerGeoSound with the GeoSound-style split at 9.55~$\sfrac{\mathrm{m}}{\mathrm{px}}$ GSD (40 epochs). Per-continent RegionWiseRecall (Eq.~\ref{eq:recal_rw}) and continent-balanced Recall$_{cb}$ (Eq.~\ref{eq:recal_cb}).}
\label{tab:geosound_regionwise}
\begin{tabularx}{\linewidth}{l|>{\centering\arraybackslash}p{0.95cm}|>{\centering\arraybackslash}p{1.1cm}*{3}{Y}}
\hline
Continent & Samples & $\text{R}_{rw}$@1 & $\text{R}_{rw}$@5 & $\text{R}_{rw}$@10 & $\text{R}_{rw}$@50 \\
\hline
Africa        & \hphantom{0}111 & 50.45 & 69.37 & 75.68 & 82.88 \\
Asia          & \hphantom{0}697 & 71.02 & 83.36 & 86.94 & 94.83 \\
Australia     & \hphantom{0}171 & 78.95 & 87.72 & 88.89 & 94.15 \\
Europe        & 2356 & 89.64 & 94.52 & 96.22 & 98.22 \\
North A.      & 5808 & 91.08 & 96.23 & 97.40 & 99.43 \\
Oceania       & \hphantom{00}57 & 40.35 & 52.63 & 57.89 & 73.68 \\
South A.      & \hphantom{0}800 & 60.62 & 78.75 & 82.62 & 94.00 \\
\hline\hline
\rowcolor{yellow!15}
Continent & Samples & $\text{R}_{cb}$@1 & $\text{R}_{cb}$@5 & $\text{R}_{cb}$@10 & $\text{R}_{cb}$@50 \\
\hline
\rowcolor{yellow!15}
Overall & 10000 & 68.87 & 80.37 & 83.66 & 91.03 \\
\hline
\end{tabularx}
\end{table}

\section*{Acknowledgements}
The authors gratefully acknowledge the Institute for Distributed Intelligent Systems for granting the computing time and providing access to the Monacum One GPU cluster at the University of the Bundeswehr Munich.


}{%
}

\end{document}